\documentclass[sigconf,nonacm]{acmart}

\graphicspath{{figs/}{figures/}{pictures/}{images/}{./}} %

\usepackage{colortbl}
\newcommand{\ie}{\textit{i.e.}}
\newcommand{\eg}{\textit{e.g.}}
\newcommand{\etal}{\textit{et al.}}

\newif\ifshowrev
\showrevfalse
\definecolor{revcolor}{HTML}{0B57D0}
\DeclareRobustCommand{\rev}[1]{\ifshowrev{\color{revcolor}#1}\else#1\fi}

\usepackage{enumitem}

\newcommand{\sysName}{\textsc{InkPulse}}

\newsavebox{\promptboxbox}
\newenvironment{promptbox}
  {\begin{lrbox}{\promptboxbox}\begin{minipage}{\dimexpr\textwidth-2\fboxsep-2\fboxrule\relax}\raggedright}
  {\end{minipage}\end{lrbox}\noindent\fcolorbox{gray!60!black}{gray!10!white}{\usebox{\promptboxbox}}}

\definecolor{noteGreen}{HTML}{66C2A5}
\definecolor{noteOrange}{HTML}{FC8D62}

\definecolor{heatblue}{HTML}{378ADD}

\copyrightyear{2027}
\acmYear{2027}
\setcopyright{cc}
\setcctype{by}
\acmConference[IUI '27]{32nd International Conference on Intelligent User Interfaces}{February 08--11, 2027}{Helsinki, Finland}
\acmBooktitle{32nd International Conference on Intelligent User Interfaces (IUI '27), February 08--11, 2027, Helsinki, Finland}
\acmDOI{10.1145/3817122.3872946}
\acmISBN{979-8-4007-2765-8/2027/02}

\makeatletter
\g@addto@macro\@copyrightpermission{\\[2pt]
  \copyright{} 2027 Copyright held by the owner/author(s).
  This is the author's version of the work. The definitive Version of Record
  will be published in \textit{32nd International Conference on Intelligent User
  Interfaces (IUI '27)}, \url{https://doi.org/10.1145/3817122.3872946}.}
\makeatother

\begin{document}

\title[InkPulse: Scalable Co-writing Analysis]{InkPulse: From Situated Observations to Scalable Analysis of Human--AI Co-writing}

\author{Ruizi Wang}
\orcid{0009-0006-3574-8379}
\affiliation{%
  \institution{University of Minnesota}
  \city{Minneapolis}
  \state{MN}
  \country{United States}
}
\email{wan01492@umn.edu}

\author{Yuxin Chen}
\orcid{0009-0006-3354-7928}
\affiliation{%
  \institution{University of Minnesota}
  \city{Minneapolis}
  \state{MN}
  \country{United States}
}
\email{chen8649@umn.edu}

\author{Peilin Li}
\orcid{0009-0008-1403-8356}
\affiliation{%
  \institution{University of Minnesota}
  \city{Minneapolis}
  \state{MN}
  \country{United States}
}
\email{li003997@umn.edu}

\author{Qian Yang}
\orcid{0000-0002-3548-2535}
\affiliation{%
  \institution{Cornell University}
  \city{Ithaca}
  \state{NY}
  \country{United States}
}
\email{qy242@cornell.edu}

\author{Qianwen Wang}
\orcid{0000-0003-1728-4102}
\affiliation{%
  \institution{University of Minnesota}
  \city{Minneapolis}
  \state{MN}
  \country{United States}
}
\email{qianwen@umn.edu}

\begin{abstract}
Effective human–AI collaborative writing depends not only on AI design choices but also on the interaction strategies people employ. 
However, studying these interactions at scale is difficult. Qualitative analysis preserves context but is labor-intensive, while automatic analyses obscure fine-grained patterns.
We present \sysName{}, a visual analytics system that helps analysts turn situated observations of individual writing sessions into inspectable, revisable, and reusable pattern specifications.
Specifically, analysts identify a promising fine-grained pattern in the visualization of human–AI interactions, explain its significance in natural language, and iteratively refine its specification to retrieve similar patterns across sessions and datasets.
Retrieved results can then reveal the relationship between co-writing outcomes and particular fine-grained patterns.
Across 15 case-derived patterns, \sysName{} shows higher retrieval precision than LLM-only pattern search.
Case studies and a user study with eight researchers show first-time users completing the workflow, operationalizing a described pattern, and independently discovering diverse fine-grained patterns, while revealing a tension between precise retrieval and serendipitous exploration.
\end{abstract}



\begin{teaserfigure}
  \centering
  \includegraphics[width=0.9\textwidth]{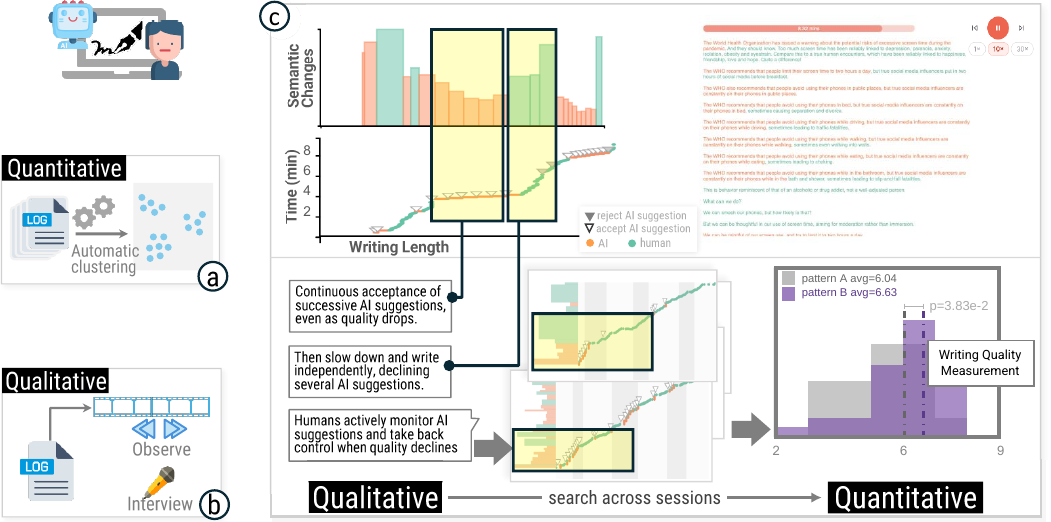}
  \caption{%
    Existing analyses of human-AI co-writing focus on either (a) quantitative approaches that automatically cluster large numbers of writing sessions but only reveal coarse-grained, global interaction patterns, or (b) qualitative approaches that manually examine limited writing sessions to generate rich insights that do not scale. By converting these interactions into searchable visual patterns, \sysName{} (c) bridges the gap between the rich, detailed insights from qualitative observations and the scalability and generalizability of quantitative methods. This figure has been designed using resources from Flaticon.com.%
  }
  \Description{A comparison of quantitative, qualitative, and InkPulse approaches to analyzing human--AI co-writing interaction logs.}
  \label{fig:teaser}
\end{teaserfigure}

\maketitle

\section{Introduction}

AI writing assistants are now widely used across creative, professional, and academic writing.
While showing promise for enhancing the productivity, creativity, and quality of human work~\cite{liang2025widespread, cui2024effects, yeverechyahu2024impact}, AI-assisted writing also carries various documented risks, including unconscious bias, over-reliance, reduced human agency and ownership, and diminished content quality~\cite{doshi2024generative, sellen2024rise}.
These divergent outcomes depend not only on the AI system itself, but also on how writers engage with it during the writing process~\cite{buccinca2021trust, wang2022extending, yang2020visual, umarova2025problematic, Nguyen2024HumanAICP}.
Understanding when AI assistance helps or harms therefore requires examining the interaction strategies through which writers incorporate AI into their process.

To study these strategies at scale, recent work has collected and quantitatively analyzed co-writing logs, which capture detailed traces of human-AI interaction (\eg, time-stamped text edits and responses to AI suggestions)~\cite{lee2022coauthor, wang2025scholawrite, zhao2024wildchat}.
To support scalable and consistent analysis across writing sessions, most existing approaches aggregate the rich details of co-writing into coarse summaries, such as a finite set of collaborative behaviors.
For example, Mysore \etal~\cite{Mysore2025PrototypicalHC} model each writing session as a sequence of high-level human--AI collaborative behaviors (\eg, revising writing intents, exploring alternative text, and adjusting style). 
By automatically detecting recurring behavioral sequences and clustering similar sessions, such analyses reveal valuable session-level patterns in co-writing~\cite{cambon2023early, jakesch2023cowriting,Yang2024InkAA, Nguyen2024HumanAICP}. However, this coarse-grained representation can aggregate away fine-grained patterns, \ie, patterns that occur within a time window rather than across the whole writing session, unfolding over variable time spans and involving different combinations of interaction events and attributes. For example, these analyses may capture how much a writer refines AI-generated text overall, while obscuring when refinement occurs, what interactions precede it, and how it unfolds across successive actions.

In contrast, qualitative studies of co-writing excel at surfacing fine-grained behaviors through manual observation and interviews~\cite{monge2025investigating, Gero2023SocialDO, Burnam2022CreativeWWA, Wan2024Felt}. 
However, these findings often remain situated observations rather than patterns that can be systematically examined across writing sessions. Because qualitative accounts rarely specify the exact logged actions that constitute a behavioral match, they cannot support \textit{pattern search}, \ie, the systematic retrieval of matching instances. Without this capability, researchers do not know whether observations from individual sessions generalize across broader contexts, or how they associate with key factors like writing outcomes and AI designs.

To close this gap, we present \sysName{}, a visual analytics system that helps researchers turn situated observations of individual writing sessions into inspectable, revisable, and reusable pattern specifications, a process we refer to as \textit{pattern operationalization}.
The system and its workflow are grounded in a formative study with five external experts experienced in analyzing co-writing logs, whose current practices and challenges shaped our design requirements (\autoref{sec:requirements}).
As shown in \autoref{fig:teaser}, analysts first identify a promising fine-grained pattern by visually examining the temporal progression of a writing session, then select the corresponding visual region and explain its significance in natural language. An LLM-based interpreter translates this input into a structured specification that analysts can inspect and iteratively refine, either by editing the specification or rejecting mismatched retrievals. 
The refined specification is then used to retrieve similar episodes across sessions and datasets, enabling analysts to examine how particular fine-grained patterns relate to writing outcomes. Across technical and empirical evaluations, \sysName{} improves fine-grained pattern search accuracy over an LLM-only baseline. It also helps analysts surface two fine-grained patterns not captured by existing session-level analyses, and examine their associations with writing outcomes. In a task-based user study, eight first-time users operationalized a pattern described in prior literature, completed the full workflow unprompted, and independently discovered eight distinct pattern types. Our studies further reveal a tension between precise retrieval and serendipitous discovery. Key contributions include:

\begin{itemize}
    \item A pattern specification formalism and a human-in-the-loop workflow that turn situated observations of human-AI co-writing into inspectable, revisable, and reusable specifications, expanding the space of patterns researchers can analyze at scale.
    \item The design and development of \sysName{}, a visual analytics system that instantiates this workflow, with an LLM-based interpreter that translates observations into specifications via visual selection, natural-language description, and example feedback.
    \item A multi-method evaluation, spanning a technical evaluation of retrieval precision, case studies, and a user study with eight researchers, that demonstrates the workflow and reveals fine-grained patterns associated with writing quality.
\end{itemize}

\section{Related Work}

\subsection{Data Analysis of Human-AI Co-Writing}

Quantitative data analysis of real human-AI collaborations provides critical insights for understanding these interactions and informing the design of better AI assistants.
Most existing studies compare writing outcomes (\eg, productivity, creativity) with versus without AI assistance or across AI designs~\cite{jakesch2023cowriting, doshi2024generative, umarova2025problematic, zamfirescu202561a, dhillon2024shaping}.
For example, AI assistance has been shown to affect users' views~\cite{jakesch2023cowriting}, reduce the diversity of ideas at the group level~\cite{doshi2024generative, padmakumar2024does}, and be associated with short-term creativity boosts but lower unassisted performance afterward~\cite{kumar2025human}.
Design factors such as scaffolding levels and Socratic questions also shape quality and productivity~\cite{dhillon2024shaping, umarova2025problematic}.
To understand how these outcomes arise, more recent studies analyze detailed writing logs such as CoAuthor~\cite{lee2022coauthor}, WildChat~\cite{zhao2024wildchat}, and ScholarWrite~\cite{wang2025scholawrite}, for which shared event schemas and process metrics have been proposed~\cite{zindulka2026quantifying}.
These studies reveal that co-writing behaviors are diverse and evolve within a session~\cite{bhat2026reactive, park2026authorship, monge2025investigating}.
To characterize such dynamics at scale, current studies mainly rely on automatic pattern discovery, clustering sessions or segments with distinctive temporal patterns and correlating them with writing performance, intents, or overreliance~\cite{Nguyen2024HumanAICP, Mysore2025PrototypicalHC, Yang2024InkAA, liu2026overreliance}.

While such aggregate analyses associate outcomes with recurring temporal patterns, they offer limited insight into fine-grained local patterns (\ie, patterns occurring within a time-window rather than across the whole writing session), which are also associated with shifts in co-writing quality.
For example, Umarova \etal~\cite{umarova2025problematic} identified two fine-grained, local patterns (mindlessly echoing AI, writer-initiated topic shift) through close observation of writing sessions, and revealed their correlation with writing quality changes across sessions.
The foundation of such analysis is turning observations into data queries that extract and compare pattern instances across sessions and datasets.
This step, however, remains a manual, pattern-specific effort.
Researchers lack systematic support for operationalizing situated observations and searching for similar instances at scale, a gap this paper aims to fill.

\subsection{Visual Analysis of Event Sequences and Behavioral Traces}
Visual analytics has been widely used to analyze event sequences in domains such as healthcare, education, and user behavior~\cite{guo2021survey}, supporting the identification of common progressions and outcomes~\cite{wongsuphasawat2011lifeflow, wongsuphasawat2011outflow, gotz2014decisionflow} as well as cohort construction, comparison, and clustering into higher-level threads and stages~\cite{krause2016coquito, guo2017eventthread, wang2021threadstates}.
Recent systems further contextualize sequences with session metadata~\cite{bernard2025ivesa}, analyze the interplay between temporal and multivariate attributes~\cite{montana2026eventbox}, and link fine-grained user behavior with work output~\cite{rzeszotarski2012crowdscape}.
\rev{In addition, some work enables analysts to specify patterns directly through regex-style queries over ordered events and their attributes~\cite{zgraggen2015queries, cappers2018eventpad}. Other work supports visual temporal queries~\cite{krause2016coquito} and queries with time-gap constraints that are interleaved with pattern mining~\cite{law2019maqui}.}
The power of these systems rests on events that are already meaningful units of analysis, such as the visit events (\eg, emergency room, ICU, exit) in electronic health records.
Co-writing logs, in contrast, record much lower-level actions (\eg, inserting \texttt{t} or deleting \texttt{s}), and sequences of such actions do not directly reveal meaningful collaborative behaviors.
Closest to our setting, StuGPTViz~\cite{chen2025stugptviz} restores analyzable units by coding student-ChatGPT interactions with a predefined schema and visualizing them at multiple temporal scales.
However, the patterns worth analyzing are often not known in advance and thus cannot be fully anticipated by a predefined schema.
Instead, they surface through researchers' in-situ observation of writing sessions, a practice our study supports and scales.

\subsection{Specifying and Operationalizing Analytic Patterns}

Turning the pattern an analyst has in mind into a specification a system can execute is a long-standing challenge in mixed-initiative visual analytics~\cite{monadjemi2026mixed}.
Visual pattern querying addresses it by letting users express a target pattern by sketch, by example, or in natural language.
Query-by-sketch systems match user-drawn shapes against sequence data~\cite{wattenberg2001sketching, ryall2005querylines, holz2009relaxed, mannino2018Qetch, zhang2024deepsketch} and extend sketch-based retrieval to images, UI screenshots, and genomics visualizations~\cite{dey2019doodle, mohian2022psdoodle, wang2023autogosling, nguyen2025multimodal}, though users often struggle to articulate their intent through sketches~\cite{lee2019you}.
Query-by-example methods instead start from an existing data instance, ranging from value-based filtering~\cite{hochheiser2004dynamic} to feedback-driven refinement of learned similarity~\cite{lekschas2020peax, yu2022pseudo, cai2019human} and alignment of learned latent dimensions with human concepts~\cite{wang2023drava}, and have been extended to graph visualizations~\cite{song2021interactive} and multivariate hierarchies~\cite{li2024hiregex}.
More recently, natural language has joined these modalities, with ShapeTalk~\cite{sun2026shapetalk} coordinating language and sketch for time-series pattern querying, Data Formulator 2~\cite{wang2025dataformulator} blending GUI and natural-language intent specification for visualization authoring, and LLM pipelines translating domain-specific analysis questions into standardized visualization specifications under human checkpoints~\cite{wang2026llmbridge}.
Reverse Mapping~\cite{nuthalapati2025reverse} similarly uses an LLM to extract structured insights from users' free-form interpretations of AI explanations and maps them back onto the visual explanations.
While these methods support approximate matching, multivariate data, and iterative refinement, their queries are often specified over the visual appearance of the patterns.
Co-writing patterns, in contrast, are typically described in high-level, domain-specific terms (\eg, \textit{``mindlessly echoing AI''}) that entangle heterogeneous actions, evolving text state, and temporal relations.

Recent approaches in AI-assisted qualitative coding translate human observations into explicit coding criteria that can be applied to annotate data at scale. Building on foundational visual analytics~\cite{chandrasegaran2017grounded}, modern systems help researchers synthesize coding rules~\cite{gebreegziabher2023patat}, induce high-level concepts~\cite{lam2024lloom}, and refine coding dimensions through human-AI feedback~\cite{meng2026chalet}. 
However, these tools search patterns directly on human-readable units, such as transcript excerpts or documents. 
Therefore, they cannot be directly applied to co-writing logs, which consist of low-level event details that are not immediately readable and require explicit specifications to map to meaningful patterns.
\section{Formative Study}
\label{sec:requirements}

Our target users are HCI and human-centered NLP researchers who investigate the dynamics of human-AI collaborative writing, seeking to obtain new knowledge about factors that shape the collaborative process, as well as to inform AI system design with interventions that promote beneficial collaborations.
To ground the design of \sysName{} in their practices, we conducted a formative interview study examining how these researchers currently analyze co-writing logs and where their analyses break down.

\subsection{Participants and Procedure}
We conducted formative interviews with five external experts with extensive experience in studying human--AI co-writing processes (E1--E3 specializing in HCI and E4--E5 in NLP).
Participants were recruited from four research institutes through mailing lists, personal connections, and snowball sampling.
Each interview was semi-structured, lasted 20--40 minutes, and was conducted via Zoom. Interviews were recorded and transcribed with participants' consent. The study protocol was approved by the Institutional Review Board of the University of Minnesota.
The interview guide asked participants to describe their current practices for analyzing co-writing processes, including the data they collect, the tools and methods they use, and the challenges they encounter.
We analyzed the interview data using an inductive coding approach informed by grounded theory~\cite{charmaz2006constructing}. Three co-authors first independently open-coded the transcripts and then met to compare codes and develop a shared coding scheme. They iteratively refined the codes and grouped them into higher-level themes through discussion. These themes informed the design requirements for \sysName{}.
In addition to the five formative interviewees, a domain expert who was already collaborating with our team contributed to the design of \sysName{} through regular meetings and is a co-author of this paper.
We do not include this expert in any claims based on the formative interviews or subsequent evaluation.

\subsection{Key Insights}

\textbf{Researchers combine close qualitative inspection with log-based analysis.}
All interviewees emphasized the need for detailed analysis of the co-writing process, drawing on data sources such as session recordings, observational notes, co-writing logs, and interviews with retrospective cued recall.
These sources support two complementary modes of analysis, close manual inspection and scripted log analysis.
Manual inspection preserves rich context but is difficult to scale.
As E3, who had analyzed 10--20 writing sessions for a research project, noted, \textit{``Fortunately, my data collection is manageable \ldots I could not imagine handling large-scale writing analysis in a similar way.''}
In contrast, some interviewees used custom Python scripts to analyze logs at scale, though these scripts tended to focus on behavioral metrics that were straightforward to operationalize, such as how frequently writers query AI suggestions.

\textbf{Analysts develop pattern hypotheses both top-down and bottom-up.}
On the top-down side, interviewees drew on domain knowledge, including cognitive science and linguistics, to identify behaviors that may reflect meaningful cognitive processes. As E4 noted, \textit{``[I decide what to look for] based on my linguistic background.''} 
Interviewees also reported discovering unanticipated patterns bottom-up through direct observation of writers at work.

Across these approaches, analysts shared a common goal, namely to identify recurring fine-grained patterns and examine how they relate to writing outcomes, writer characteristics, and AI system design choices.
However, two challenges keep most of these patterns out of their current analyses.

\textbf{Qualitative observations are difficult to operationalize.}
\label{challenge:identify}
Interviewees reported that patterns of interest often cannot be captured by a single metric (\eg, the proportion of AI-generated text), but instead depend on multiple features, including interaction event sequences, properties of the resulting text, and the context and stage of writing. Many of these features lack a single, universally applicable measure and must be iteratively refined with analysts in the loop. 
For example, repeatedly accepting AI suggestions despite deteriorating suggestion quality may indicate over-reliance, but operationalizing this pattern requires defining what counts as \textit{repeatedly}, how to measure \textit{deteriorating} quality, and over what time window it should hold. As a result, such patterns often remain qualitative observations of individual cases rather than being systematically examined across sessions.

\textbf{Similar patterns can differ structurally across sessions.}
\label{challenge:associate}
Assessing a pattern’s broader significance at scale requires locating comparable instances across sessions so that analysts can relate its occurrence to outcomes or other factors. However, similarity between co-writing episodes is often semantic rather than structural, as the same pattern may unfold through different event sequences, durations, and writing contexts. For example, repeated acceptance of deteriorating AI suggestions may indicate over-reliance, yet comparable instances can vary in how often suggestions are accepted, how their quality declines, and when the behavior occurs in the writing process. Determining whether such episodes instantiate the same pattern therefore requires semantic judgments that fixed queries over event fields cannot readily capture. As E2 noted, \textit{``I noticed some subtle patterns, but haven't incorporated them into my current analysis yet due to these implementation challenges.''}

\subsection{Design Requirements}

Based on these findings, we derived four requirements for supporting the analysis of human--AI co-writing processes.

\begin{enumerate}
    \item[\textbf{DR.1}]
    \label{req:context}
    \textbf{Support contextual inspection of interaction events and evolving text.}
    Because meaningful patterns often emerge through close observation, analysts need to examine writing actions together with the text they produce and the surrounding temporal context. 
    The tool should make this joint context accessible without requiring researchers to replay entire writing sessions.

    \item[\textbf{DR.2}]
    \label{req:operationalize}
    \textbf{Support progressive operationalization of qualitative observations.}
    Patterns recognized during inspection are often initially underspecified and depend on semantic judgments (\eg, whether an idea is novel or an edit is substantial).
    The tool should make these judgments explicit and revisable against the data rather than fixing a definition upfront.

    \item[\textbf{DR.3}]
    \label{req:search}
    \textbf{Generalize observed patterns across structurally diverse episodes.}
    Because the same fine-grained pattern may appear through different event sequences, durations, and text changes, the tool should help analysts locate semantically comparable instances across sessions rather than relying only on exact event-level queries.

    \item[\textbf{DR.4}]
    \label{req:compare}
    \textbf{Relate recurring patterns to factors of analytical interest.}
    Once instances of a pattern have been retrieved, analysts need to examine how its occurrence varies with factors such as writing outcomes, writer characteristics, or AI system conditions.
    The tool should therefore support comparing sessions based on pattern occurrence while retaining access to the underlying episodes for interpretation.
\end{enumerate}

\begin{figure*}[t]
    \centering
    \includegraphics[width=0.85\textwidth]{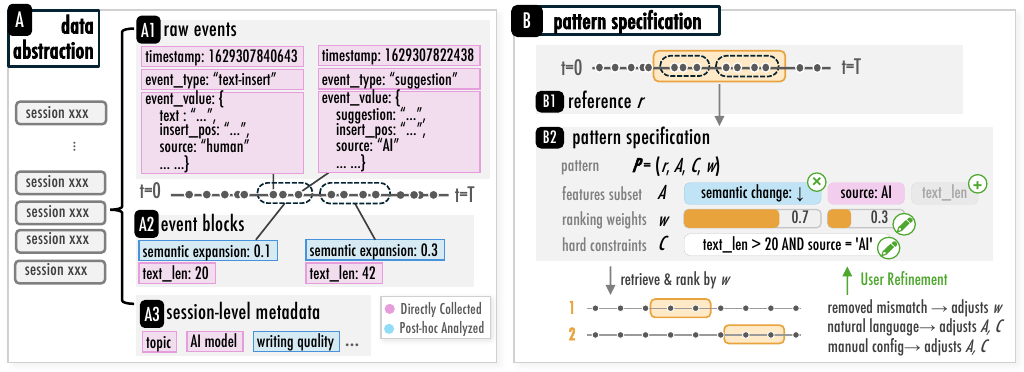}
    \caption{\textbf{Data Abstraction and Pattern Specification.} (A) Each session is organized at three levels, from raw events (A1) through event blocks (A2) to session-level metadata (A3). (B) A user-selected reference episode (B1) is operationalized into a pattern specification (B2) that retrieves and ranks matching spans and is iteratively refined by the user.}
    \Description{A two-panel diagram, the left showing raw events grouped into event blocks with session metadata, the right showing a pattern specification card with features, weights, and constraints, two retrieved matches, and refinement arrows.}
    \label{fig:data-workflow}
\end{figure*}

\section{
Fine-Grained Patterns with \sysName{}
}

Guided by the requirements in \autoref{sec:requirements}, this section presents the data and pattern representations that underlie \sysName{}, the analysis workflow built on them, and the supporting visual interface.

\textbf{Example Data.}
In the remainder of this section, we use the argumentative writing dataset from \cite{lee2022coauthor} as a running example to illustrate the functionality of \sysName{}.

\subsection{Data Abstraction and Pattern Specification}
\label{subsec:data-abstraction}

\sysName{} builds its analysis on three layers, the common structure of existing co-writing logs, a data abstraction introduced upon that structure, and fine-grained patterns defined over the abstraction.

\subsubsection{Raw Logs}
A co-writing log dataset is a collection of writing sessions from multiple writers, with each session capturing the full process of producing a writing artifact.
\sysName{} adopts the log format of CoAuthor~\cite{lee2022coauthor}, a representative format that is adopted by various co-writing datasets~\cite{lee2022evaluating, wang2025scholawrite} and in co-writing analyses~\cite{Yang2024InkAA, umarova2025problematic}.
Each session is recorded as a sequence of low-level events, such as text insertions and deletions, cursor movements, and requests for, acceptances of, or dismissals of AI suggestions, with each event carrying a timestamp, an event type, and the associated values (\eg, the inserted string and its position).
This granularity suffices to fully replay the writing state at any moment.

\subsubsection{Data Abstraction}
Upon this common raw schema, \sysName{} introduces an abstraction that organizes each session across three hierarchical levels, namely (1) \textbf{raw events} $E = (e_1, \ldots, e_t)$, directly from the raw logs, (2) \textbf{event blocks} $B = (b_1, \ldots, b_n)$, aggregated runs of consecutive events $b_i = (e_p, \ldots, e_q)$, and (3) \textbf{session-level metadata} $M$ (\eg, writing topic, quality scores), as shown in \autoref{fig:data-workflow}A.
Event blocks are the unit at which analytical features are defined.
A user-selected boundary scheme determines the block boundaries, splitting $E$ at chosen moments such as human--AI interactions (whenever a human--AI interaction is initiated)~\cite{Yang2024InkAA}, sentence or paragraph completions, or fixed time windows~\cite{umarova2025problematic}.
For the running example, we bound blocks at human--AI interactions, a scheme that proved effective for capturing human--AI interaction dynamics in our experiments.
Each block $b_i$ carries a feature vector $\mathbf{f}(b_i)$, with entries such as its text length, duration, contributor (human or AI), and the semantic change it introduces.
These features and the session metadata can be logged directly or derived post hoc through computational measures or expert labeling.
Since no single measure suits all writing contexts, \sysName{} allows users to substitute their own.
To illustrate the functionality of \sysName{}, we added two post-hoc measurements (semantic change and writing quality), as defined in the case studies (\autoref{sec:case-studies}).

\subsubsection{Pattern Specification}
Building on these blocks, we write $\mathbf{f}(b_i, \ldots, b_j)$ for the feature vector of a contiguous span, including features defined within and across its blocks.
A fine-grained pattern constrains or prioritizes a subset of these features.
As shown in \autoref{fig:data-workflow}B, \sysName{} represents each operationalized pattern as
\[
P = (r, \mathcal{A}, C, w),
\]
The reference episode $r$ is a user-selected span that grounds the operationalization, while $\mathcal{A}$ contains the typed attributes used to rank candidates.
The set $C$ contains hard constraints and span rules that define admissible candidates, and $w$ records the relative importance of the ranking attributes.
Span rules specify length bounds, ordered anchors, and permitted gaps, which allows retrieved occurrences to contain different numbers of blocks from $r$.
In \autoref{fig:data-workflow}B2, for example, an AI-contributed block serves as an anchor, while a decreasing semantic-change trend contributes to candidate ranking.
A saved specification also records the distance threshold $\tau$, segmentation configuration, feature versions, and normalization settings.
These fields support reproducible execution without changing the four-part representation of $P$.

\textit{Ambiguity.}
Because the reference episode instantiates every available feature, it cannot by itself determine which properties express the analyst's intent.
Relationships stated in the analyst's description may become hard constraints in $C$, while other properties of the reference remain soft attributes in $\mathcal{A}$.
Terms that require an unspecified numeric threshold are presented for resolution rather than converted automatically.

\textit{Expressiveness.}
Attributes and constraints can describe individual blocks, sequential relations, aggregates, trends, and source sequences; constraints can additionally express ratios and session position.
Ordered anchors represent required events, while gap rules determine whether intermediate blocks are constrained.
Consequently, every retrieved occurrence remains a contiguous span, but its length need not equal that of the reference episode.

\textit{Refinement.}
Users can refine $\mathcal{A}$ and $C$ through direct manipulation or natural-language requests.
For natural-language revisions, \sysName{} presents a validated specification change for inspection before applying it.
Users may also mark retrieved examples as rejected, which updates $w$ and reranks the candidates.
The interpretation prompt, validation procedure, and feedback rule are reported in \autoref{app:prompt-interpreter} and \autoref{app:pattern-execution}.

When an analyst saves a pattern, a session is annotated as containing it if at least one candidate satisfies $C$ and has a distance at or below $\tau$.
Pattern presence then becomes session-level metadata that supports grouping and comparison.
Reusing a specification across datasets requires compatible feature definitions and an identical or reproducible segmentation scheme.
\sysName{} reports incompatible requirements rather than silently removing them, which keeps the operationalization visible and revisable.

\begin{figure}[ht]
    \centering
    \includegraphics[width=\linewidth]{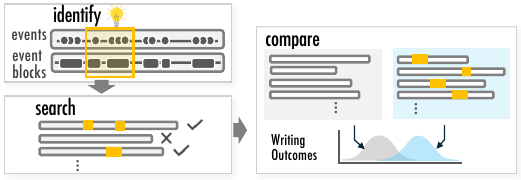}
    \caption{A three-stage analysis workflow, in which analysts identify a fine-grained pattern within a session (top left), operationalize it into an explicit specification to search across sessions (bottom left), and compare session groups with and without the pattern (right).}
    \Description{The InkPulse workflow progresses from browsing sessions and selecting a region, through operationalizing and searching for similar patterns, to comparing outcomes between groups with and without a selected pattern.}
    \label{fig:workflow}
\end{figure}

\subsection{An LLM-Supported Three-Stage Analysis Workflow}
\label{subsec:workflow}

\sysName{} answers the design requirements in \autoref{sec:requirements} through a three-stage analysis workflow (\autoref{fig:workflow}).

\begin{figure*}[ht]
    \centering
    \includegraphics[width= \textwidth]{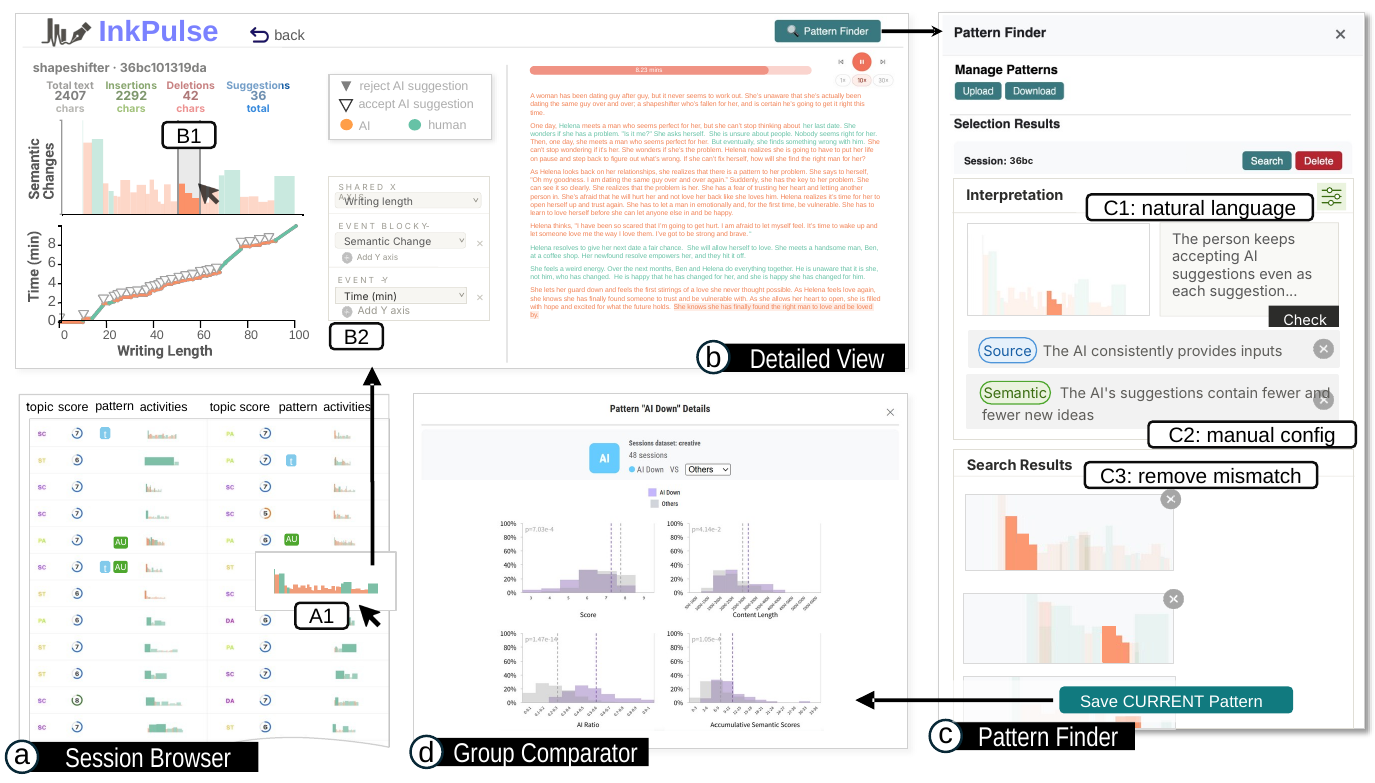}
    \caption{\textbf{Interface Overview}. \sysName{} supports the analysis of human–AI co-writing via four main components, (a) Session Browser for exploring and selecting sessions, (b) Detailed View for inspecting event sequences and marking patterns, (c) Pattern Finder, where users describe a pattern in natural language (C1), edit the interpreted specification (C2), and curate retrieved results (C3), and (d) Group Comparator for analyzing correlations between patterns and writing outcomes.}
    \Description{Four coordinated InkPulse views, a grid of session summaries, a detailed event timeline and text panel, a visual-pattern query and result view, and charts comparing session-level outcome distributions.}
    \label{fig:interface}
\end{figure*}

\begin{enumerate}
    \item[\textbf{G.1}] \textbf{Initial Discovery}
    \label{goal:identify}
    To start with, effective visualizations provide users a quick overview of a complete writing session without replaying recordings (DR.1).
    Users perform this stage in the Session Browser (\autoref{fig:interface}a), which displays all writing sessions in the dataset, and the Detailed View (\autoref{fig:interface}b), where they inspect a selected session and mark temporal regions that exhibit potentially meaningful fine-grained patterns, which serve as the reference episode $r$ of a specification.
    Discovery accommodates both hypothesis styles observed in our formative study, as analysts may notice unanticipated patterns bottom-up while browsing, or bring a top-down hypothesis and locate a concrete instance that grounds its specification.
    \item[\textbf{G.2}] \textbf{Pattern Operationalization and Search}
    \label{goal:search}
    With a pattern of interest identified, users turn the observation into an explicit pattern specification (\autoref{subsec:data-abstraction}) and use it to search for similar patterns across all writing sessions, examining the pattern beyond individual cases (DR.2, DR.3).
    The Pattern Finder (\autoref{fig:interface}c) supports iterative refinement of the specification, \ie, determining what constitutes genuine instances of the target pattern versus unrelated behaviors, with the LLM-based mechanism detailed below.
    \item[\textbf{G.3}] \textbf{Correlation Analysis}
    \label{goal:correlation}
    By saving a searched pattern, its presence becomes additional session-level metadata, and sessions can be grouped based on the presence of specific fine-grained patterns.
    In the Group Comparator (\autoref{fig:interface}d), these groups can then be compared across various measurements, such as the writing quality scores described in \autoref{sec:case-studies}, to assess whether and how the identified fine-grained patterns are associated with writing outcomes (DR.4).
\end{enumerate}

\textbf{LLM-Supported Interpretation and Deterministic Search.}
Unlike conventional visual pattern search that follows changes in one or a few attributes~\cite{lekschas2020peax, ryall2005querylines,guo2021survey,sun2026shapetalk}, selected co-writing episodes may involve several interacting features.
An initial checklist-based design proved tedious for users and encouraged reliance on preset selections.
We therefore use an LLM-based interpretation layer to help analysts express the intended relationships while keeping the resulting specification inspectable and revisable, because how LLM outputs are presented shapes whether users verify them~\cite{villavicencio2026uncertainty}.

Given a natural-language description $d$ and a selected region $R$, the interpreter uses the reference episode and the available feature catalog to propose $\mathcal{A}$ and $C$.
Relationships stated by the analyst may become hard constraints, whereas other properties observed in the reference remain soft ranking attributes.
Features designated as outcomes are excluded from retrieval so that they cannot also determine pattern membership.
The proposed specification is validated and presented for inspection in \autoref{fig:interface}C2.
The complete prompt and output schema appear in \autoref{app:prompt-interpreter}.

After interpretation, a deterministic engine enumerates candidate spans, binds their ordered anchors, and evaluates the hard constraints.
For a candidate $\mathbf{b}$, filtering is expressed as
\[
C(\mathbf{b}) = \bigwedge_{c \in C} \phi_c(\mathbf{b}),
\]
where $\phi_c$ is the deterministic predicate associated with constraint $c$.
Candidate length follows the span rules rather than the length of $r$, which supports occurrences with different numbers of blocks.
The engine may compile typed constraints into parameterized SQLite predicates, but it never executes model-generated SQL.

The retained candidates are ranked against the reference using
\[
    D(p,\ r) = \sum_{a_i \in \mathcal{A}}
    w_i \cdot \left| \delta_{a_i}(p) - \delta_{a_i}(r) \right|
\]
where each $\delta_{a_i}$ is a feature-specific descriptor normalized to $[0,1]$.
When analysts mark retrieved examples as rejected, \sysName{} updates $w$ and reranks the candidates without changing the hard constraints.
Before saving the pattern, the analyst selects $\tau$ while inspecting the ranked results.
The normalization methods, feedback rule, and session-membership procedure appear in \autoref{app:pattern-execution}.

\subsection{Interface}

As shown in \autoref{fig:interface}, \sysName{} instantiates this workflow through four coordinated views, which we describe in turn.

\subsubsection{Session Browser}
\label{subsec:session-browser}
The Session Browser (\autoref{fig:interface}a) enables users to quickly browse all writing sessions in a dataset and locate sessions of interest for detailed examination.
Each session is represented as a horizontal strip containing customizable session-level attributes (\eg, writing topic, quality scores), followed by a bar chart that visually summarizes the writing process throughout that session.
Each bar represents an event block, and color indicates the type of the event block, such as the main contributor of the content (AI or human writing), or the intention of writing (add, revise, delete).
The x-axis represents writing progress (either cumulative text length or time), while the y-axis shows the changes introduced by each event block (\eg, development of new ideas, shifting of opinions).
For example, \autoref{fig:interface}(A1) shows a writing session where the human contributed significantly both at the beginning and near the end (tall green bars on the left and right), while the middle portion was dominated by AI-generated text that introduced minimal novel ideas (short orange bars in the center).
Users can order sessions based on session-level attributes, such as ranking all sessions in descending order of quality scores, or click on a session of interest to open the Detailed View for further examination.

\subsubsection{Detailed View}
As shown in \autoref{fig:interface}b, the Detailed View presents a close inspection of a single writing session.

The left panel displays quantitative measurements at two levels of granularity (event level and event block level) rendered as linked visualizations.
Event blocks can be selected across views to highlight the corresponding segment.
Unlike prior event-based visualizations that focus primarily on the sequence of events themselves, our design foregrounds the changes introduced by each event, surfacing how the writing evolves rather than merely recording what occurred.
Users have full control over which measures are displayed, drawing from both event-level and event block-level features in the dataset as well as features derived from them.
For event blocks specifically, we display delta values rather than cumulative totals, providing a clearer view of the incremental change associated with each block.
Users can flexibly select and map different features to the x- and y-axes (\autoref{fig:interface}B2), facilitating the exploration of diverse feature relationships and the identification of reference episodes. 

The right panel shows the full writing process as a reconstructed text view.
Using the session logs, we recover the writing state at each moment in time, enabling users to replay the session from start to end at variable speed, or to jump directly to a point of interest by clicking a region in the left panel.
The two panels are fully linked.
Clicking a point or bar in the visualization updates the text panel to the corresponding writing state, establishing a seamless connection between quantitative patterns and their textual context. \rev{Users can also open the same view for any retrieved result during pattern search, with the matched blocks highlighted in the chart and the corresponding text marked in the text panel.}

\begin{figure}
    \centering
    \includegraphics[width=\linewidth]{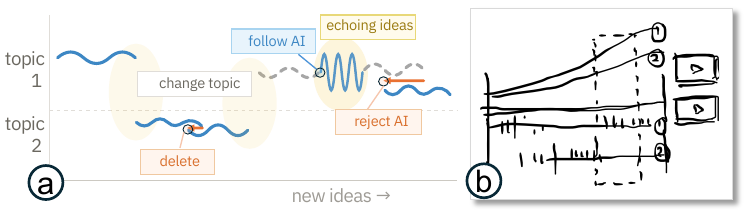}
    \caption{\textbf{User-centric Iterative Design Process}. (a) A trajectory-based alternative design.
    (b) Visualization sketches created by domain experts.}
    \Description{Two design stages shown side by side, an early multicolored trajectory with text annotations and hand-drawn timeline sketches produced by domain experts.}
    \label{fig:alternative}
\end{figure}

We arrived at this design after exploring alternatives with domain experts.
An early trajectory-based design encoded the introduction of new ideas along the x-axis, writing topic along the y-axis, and event types through color and line style (\autoref{fig:alternative}a), yet experts found it difficult to interpret even with a legend and annotated examples.
Rather than a novel encoding, they preferred a familiar chart layout in which the x-axis encodes a monotonically increasing progress measure, as reflected in their sketches (\autoref{fig:alternative}b) that directly informed the Detailed View design.

\subsubsection{Pattern Finder}
The Pattern Finder (\autoref{fig:interface}c) supports the operationalization and search stage described in \autoref{subsec:workflow}.
Users select a reference region in the Detailed View and describe the intended pattern in natural language (\autoref{fig:interface}C1).
They then inspect the proposed specification and any unresolved terms in C2, where they can revise the specification directly or request a validated natural-language change.
\rev{Retrieved results are first screened through their visual previews, and ambiguous matches can be verified against the underlying text in the Detailed View before the analyst keeps or rejects them.} After labeling retrieved results as matches or mismatches in C3, users select the distance threshold $\tau$ and save the refined pattern for downstream comparison.

\subsubsection{Group Comparator}
The Group Comparator (\autoref{fig:interface}d) supports the correlation analysis stage by comparing sessions associated with different fine-grained patterns.
A session belongs to a pattern group when at least one candidate satisfies the saved hard constraints and has a distance at or below $\tau$.
Users may compare two saved pattern groups or contrast sessions containing a pattern with the remaining sessions.
Outcome features are available for these comparisons but are excluded from pattern retrieval, which prevents them from determining the groups being evaluated.
The comparator presents overlaid histograms for configurable outcomes such as writing quality, cumulative semantic change, text length, and AI contribution ratio.
Differences between groups are assessed using Welch's two-sample t-test.

\subsection{Extensibility and Implementation}
\label{subsec:implementation}

\textbf{Extensibility.}
Users control the attributes available at the event, block, and session levels.
Each imported dataset supplies a typed feature catalog, and saved specifications refer to stable feature identifiers rather than database column names.
Before reusing a specification, \sysName{} checks feature compatibility and the reproducibility of the segmentation scheme.
Missing or incompatible requirements are reported to the analyst.
Documentation and executable scripts for processing and importing new datasets are available in our public repository.

\textbf{Implementation.}
\sysName{} is a web application implemented in JavaScript and TypeScript using Svelte, Chart.js, and D3.
Imported block sequences are stored in SQLite or JSON and feature catalogs as CSV files, while validated specifications and their execution metadata are stored in IndexedDB.
A deterministic query engine performs candidate generation, constraint evaluation, and similarity ranking after validating the LLM-produced specification.
Further details about execution, feedback, and reproducibility appear in \autoref{app:pattern-execution}.
Our code and an online demo are publicly available at \url{https://github.com/Visual-Intelligence-UMN/Ink-Pulse}.

\section{Case Studies}
\label{sec:case-studies}

Collaborating with domain experts, we assessed the analysis workflow of \sysName{} through case studies on six human--AI co-writing datasets, namely two unpublished datasets from our collaborators, the creative and argumentative writing datasets from~\cite{lee2022coauthor}, and \rev{the metaphor and dialogue datasets} from~\cite{lee2022evaluating}, spanning both Q\&A-style interaction and in-line AI suggestions.
Due to space constraints, we report a subset of the analyses here, with the four public datasets explorable in our online demo and the saved pattern specifications included in the supplementary materials \rev{for inspecting the matched sessions and comparisons.}
These analyses are exploratory, as the underlying data are observational, sessions from the same writer are not independent, and comparisons are not corrected for multiplicity, so we report associations rather than behavioral conclusions.

\textbf{Data:}
We use the creative writing dataset (830 sessions) and the argumentative writing dataset (615 sessions) from CoAuthor~\cite{lee2022coauthor}, where crowd-sourced participants wrote with given prompts and could request GPT suggestions and subsequently accept, dismiss, or modify the provided text.
\rev{In consultation with our collaborators, we selected two post-hoc measures to illustrate our analysis workflow: (1) the semantic change introduced by each event block (temporal-level) and (2) an overall quality score for the final text (session-level). Following prior work that uses embedding-space distance to quantify semantic similarity and distinguish document revisions~\cite{zhu2017semantic,reimers2019sentence}, we measure embedding distance as a proxy for semantic displacement between successive document states. 
For writing quality, drawing on evidence that rubric-guided LLMs perform well in automated essay scoring~\cite{yancey2023rating,pack2024large}, we prompt LLMs to rate creativity and coherence on a 0--5 scale and sum them into a 0--10 composite score (\autoref{app:prompt-eval}). 
Both measures remained stable across run-to-run and cross-LLM robustness checks (\autoref{app:robustness}).}

\subsection{``Human follows AI'' is Not Necessarily Bad}
\begin{figure}
    \centering
    \includegraphics[width=\linewidth]{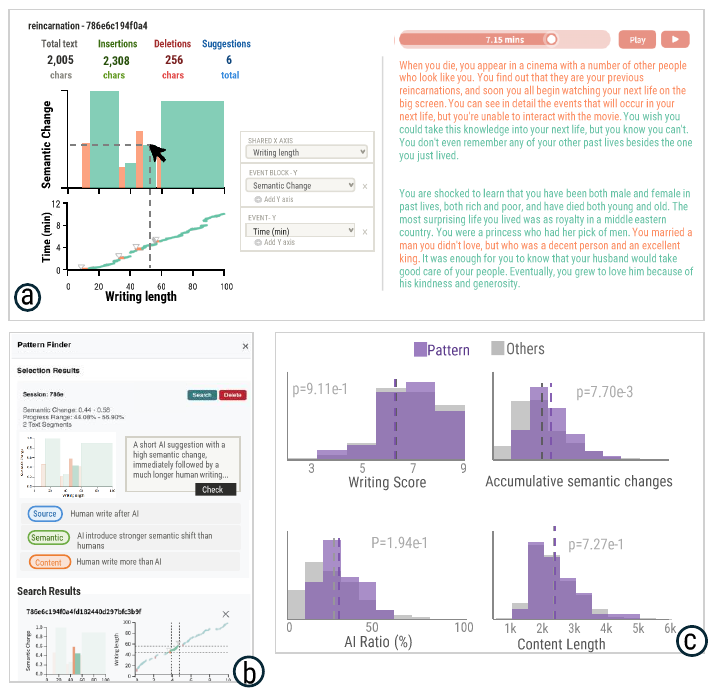}
    \caption{\textbf{\texttt{AI-Lead/Human-Expand} in creative writing.} (a) Short AI topic shifts expanded by the writer in a session. (b) Retrieved matches. (c) Sessions with vs.\ without the pattern.}
    \Description{A detailed co-writing timeline highlights an AI contribution followed by longer human writing, a search-results panel shows similar episodes, and distribution charts compare sessions with and without the pattern.}
    \label{fig:case-humanExpands}
\end{figure}

With increasing concerns about over-reliance on AI, it is natural to assume negative outcomes when human writing extensively follows AI suggestions, as exemplified by Umarova \etal's concept of ``Mindless Echoing''~\cite{umarova2025problematic}.
To examine this assumption, we visually scanned the creative writing dataset in the Session Browser for such patterns, \ie, a tall, narrow orange bar followed by a shorter, wider green bar (\autoref{fig:case-humanExpands}).
The pattern appeared in sessions across a wide range of quality scores, making the browsing result inconclusive.
We therefore examined a high-scoring session in the Detailed View (\autoref{fig:case-humanExpands}a), clicking the bars within the region to read the corresponding text in the Text Panel.
The AI contributions proposed ideas for topic shifts, namely brief text segments introducing large semantic changes, while the human contributions expanded these ideas with extensive details.

To operationalize this observation, we selected the visual region, described it as \textit{``A short AI suggestion with a high semantic change, immediately followed by a much longer human writing block whose semantic change is lower than the AI suggestion's''}, and searched for similar patterns with the Pattern Finder (\autoref{fig:case-humanExpands}b).
After reviewing the retrieved sessions, we saved the specification as \texttt{AI-Lead/Human-Expand} and used the Group Comparator to compare sessions containing the pattern against the rest of the dataset.
As shown in \autoref{fig:case-humanExpands}c, the two groups showed no significant differences in overall writing quality, content length, or AI contribution ratio, while sessions with the pattern showed significantly higher cumulative semantic changes, suggesting the incorporation of more diverse ideas and twists.
Following AI suggestions is thus not necessarily problematic, and its association with writing outcomes appears to depend on whether writers passively echo AI output or actively build upon AI ideas with their own expansion.

\begin{figure}
    \centering
    \includegraphics[width=\linewidth]{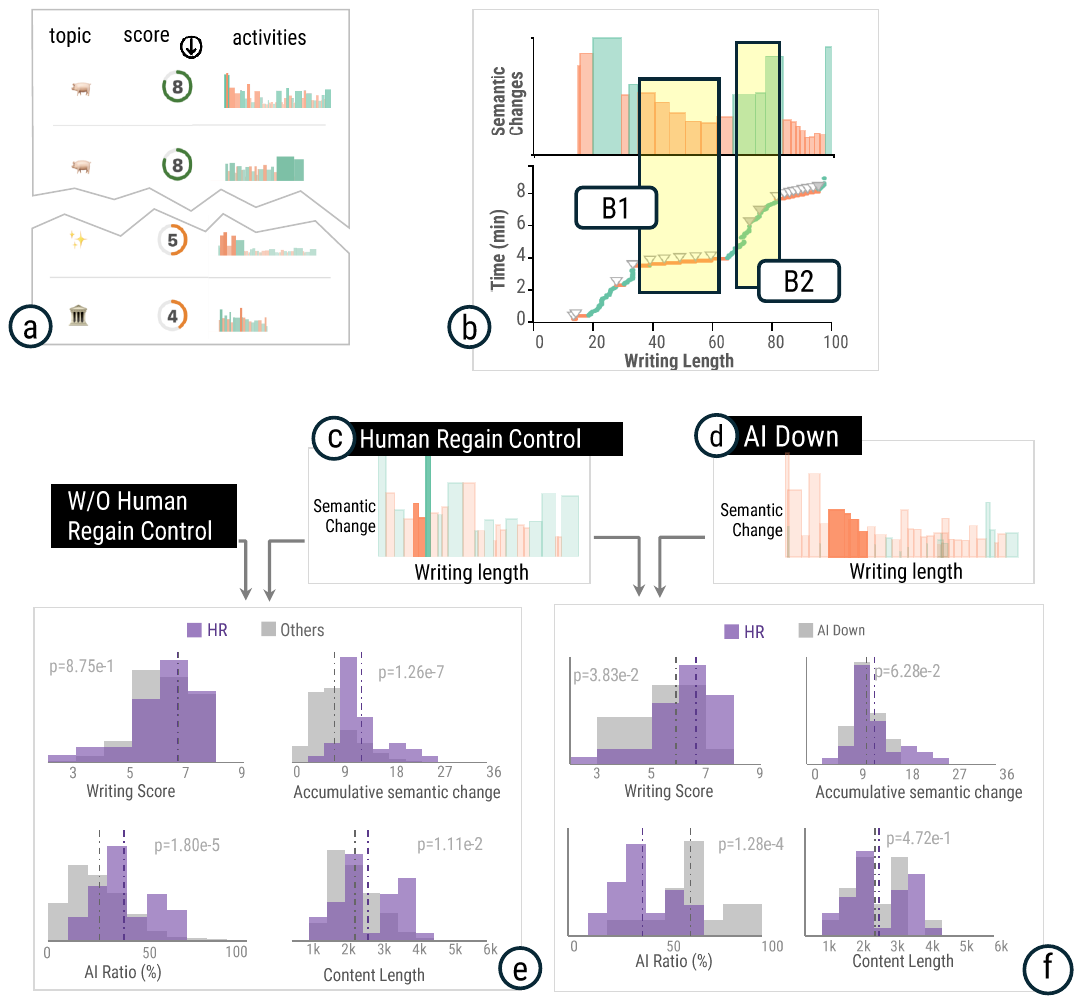}
    \caption{\textbf{\texttt{Human Regain Control}.} (a) Consecutive AI acceptance in high- and low-quality sessions. (b) The Detailed View shows one such session in detail. (c--f) Comparisons with other sessions and \texttt{AI Down}.}
    \Description{A sequence of panels traces repeated AI acceptance, declining semantic-change bars, later AI rejection and resumed human writing, similar retrieved patterns, and outcome distributions for comparison groups.}
    \label{fig:case-humanRegain}
\end{figure}

\subsection{``Human Regain Control'' Is Associated with Better Writing than Passive Acceptance}
\label{subsec:case-regain-control}
Many writing sessions in the Session Browser contain periods in which writers accepted multiple AI suggestions consecutively, appearing in both high- and low-scoring sessions (\autoref{fig:case-humanRegain}a).
In a high-scoring session, the Detailed View revealed the writer accepting a series of suggestions within a short timeframe while the semantic changes of these suggestions declined (B1), then rejecting subsequent suggestions and resuming independent writing with higher semantic contributions (B2).
This behavior suggests that the writer was actively monitoring suggestion quality rather than blindly accepting whatever the AI proposed.
We operationalized this observation and saved the resulting specification as \texttt{Human Regain Control} (c).
Compared with all other sessions, sessions with this pattern showed higher cumulative semantic changes, longer writing, and greater AI contribution ratios, while writing quality remained comparable (e).
For a more informative comparison, we further compared them against sessions containing multiple declining-quality AI suggestions regardless of subsequent user actions, saved as \texttt{AI Down} (d).
Sessions where writers regained control showed significantly higher quality scores and substantially lower AI contribution ratios (f), suggesting that noticing and reacting to declining suggestions is associated with better outcomes.

\subsection{Writing Task Matters}
The association between patterns and writing outcomes also varies across writing tasks, which we illustrate with the two saved patterns (\autoref{fig:case-writing} in the Appendix).
For \texttt{AI-Lead/Human-Expand}, \rev{AI contribution ratios did not differ significantly between sessions with and without the pattern in either task (a1, a2).}
\rev{The pattern was associated with higher cumulative semantic changes in creative writing (b1), while the difference was not significant in argumentative writing (b2).}
For \texttt{Human Regain Control}, the pattern was associated with higher AI contribution in both tasks (c1, c2) but with longer content only in creative writing (d1, d2).
\rev{One possible explanation is that writers tend to maintain control over their core ideas in argumentative writing, while creative writing is more open-ended and encourages content expansion, though testing such explanations requires dedicated studies.}

\section{Technical Evaluation of Pattern Search}
\label{sec:tech-eval}

\textbf{Setup.}
We evaluate the pattern search component of \sysName{} using 15 representative fine-grained patterns collected from the case studies, covering a range of human-AI writing behaviors including role alternation, semantic change trends, and authorship sequences.
While these testing patterns do not exhaust the full space of possible interactions, they cover a representative range of common human-AI writing behaviors.
We classify each pattern as easy, medium, or hard based on its complexity, considering the number of attributes involved and how much the pattern may vary across sessions.
For each pattern, we provide the selected region of the visualization as well as a textual description of the pattern.
Two co-authors independently evaluated the top 20 returned results of each method while blind to which method produced them, and disagreements were resolved through discussion with a third author.
A returned result was counted as correct if the judges agreed it exhibited the target pattern.
We report precision, the fraction of returned results judged correct, as the primary metric, with all numbers averaged over three independent runs.
We report precision rather than recall, as exhaustively annotating every instance of each pattern across hundreds of sessions is impractical, and precision directly reflects what analysts consume, namely the returned results they review, curate, and save.
Moreover, false positives entering a saved pattern would distort downstream group comparisons, whereas missed instances only dilute them, making precision the more consequential error to control.
The 15 patterns emerged from case studies conducted with our collaborating domain experts.
These results are complemented by the user study (\autoref{sec:user-study}), in which participants used the system for the first time and were not involved in its iteration.

\textbf{Conditions.}
We compare three conditions.
\rev{Using the same LLM backbone, an \textbf{LLM baseline} directly translates the textual description and selected visual region into SQL retrieval queries via prompting. These raw queries then undergo post-processing, where features are patched against the same sliding-window SQL template used by \sysName{} to minimize compilation errors and ensure a fair comparison.}
\textbf{\sysName{} without interaction} generates the pattern specification and executes it without any user refinement.
The \textbf{full system} additionally allows up to five refinement actions, namely editing the selected features of the specification (\eg, removing features or ratio-based constraints), which regenerates the SQL query, and curating the results by removing irrelevant patterns.
The refinement actions were performed by the authors, who knew the target pattern, so the full-system condition reflects an informed-user upper bound rather than first-use performance.
The original input was kept fixed across all conditions, restricting interactions to the system-generated specification and the retrieved results to avoid confounds from input changes.
Full details of the patterns and prompts are provided in the supplementary materials.

\begin{figure}[t]
    \centering
    \includegraphics[width=\linewidth]{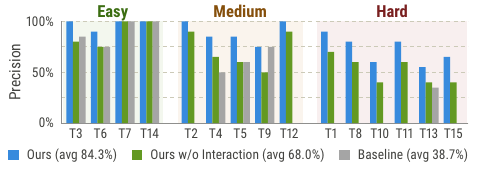}
    \vspace{-2em}
    \caption{Comparing \sysName{} and an LLM Query Baseline on Pattern Search Precision.}
    \Description{A chart comparing pattern-search precision for InkPulse, a pure-LLM baseline, and a no-interaction ablation across the evaluated patterns.}
    \label{fig:performance}
\end{figure}

\textbf{Result Analysis.}
\autoref{fig:performance} summarizes the overall results, with per-pattern breakdowns reported in \autoref{tab:prompt-comparison} in the Appendix.
\rev{When using GPT-4o as the default backbone, our full approach achieves an average precision of 84.3\%, substantially outperforming the prompting-based LLM baseline (38.7\%).
This advantage holds across other LLM backbones: our approach reaches 89.6\% with GPT-5.6 Terra (vs.\ 57.3\% for the baseline) and 74.3\% with Claude Haiku 4.5 (vs.\ 57.0\% for the baseline).}

\rev{Stratifying tasks by difficulty explains where these gains originate.
On easy tasks, all methods perform comparably, indicating that straightforward patterns with unambiguous visual features are within reach of direct SQL generation.
However, the performance gap widens considerably on medium and hard tasks; on hard tasks, the LLM baseline drops sharply to 5.8\% with GPT-4o and to roughly 35\% with the other two backbones.}

\rev{The no-interaction ablation further isolates the contribution of human-in-the-loop refinement. With GPT-4o, removing user interaction reduces average precision from 84.3\% to 68.0\%, with the sharpest drops occurring on hard tasks where initial feature specifications are prone to ambiguity. The performance drop is smaller on stronger backbones---from 89.6\% to 83.0\% for GPT-5.6 Terra and from 74.3\% to 70.6\% for Claude Haiku 4.5. Overall, while an LLM's initial semantic interpretation provides a solid starting point, interactive user refinement is critical for resolving complex or ambiguous patterns.}

\textbf{Error Analysis.}
The two methods fail differently.
\rev{The LLM baseline fails hard, returning zero correct results on 7 of the 15 patterns with GPT-4o and on 5 patterns with each of the other two backbones. Four patterns (T8, T10, T12, and T15) fail across all three backbones,} as direct SQL generation either produced syntactically invalid queries or overly restrictive conditions that returned few or no results.
Our method avoids these hard failures by decoupling semantic interpretation from query construction, letting users inspect and adjust the specification before the search is executed.
Its residual errors instead stem from the limits of range-based SQL filtering, which can be too strict and miss relevant instances or too broad and admit irrelevant ones.
For example, both methods struggle on T13, whose target exhibits a globally increasing trend that the input description never states explicitly, and the generated constraints enforce only local pairwise relationships rather than a consistent monotonic increase.

\section{User Study}
\label{sec:user-study}

To examine whether researchers can drive the pattern operationalization workflow on their own, we conducted a task-based user study with eight researchers.
While the technical evaluation (\autoref{sec:tech-eval}) measures retrieval precision across many patterns under controlled refinement, the user study observes first-time users, who were not involved in the system's design or iteration, as they operationalize a described pattern and discover new ones.

\subsection{Study Design}
\label{subsec:study-design}

We recruited eight researchers (P1--P8) who analyze interaction or behavioral log data as part of their research.
All were PhD students or researchers who had completed at least one prior project analyzing human behavior and co-writing logs.
None of them took part in the formative study (\autoref{sec:requirements}) or had seen \sysName{} before.
Sessions were conducted remotely over video call with screen sharing and were recorded with participants' permission.

Each session ran for about one hour and had four phases.
First, a tutorial demonstrated the interface end to end using the \texttt{Human Regain Control} pattern reported in \autoref{subsec:case-regain-control}, which was not reused in any later task.
Second, in a directed search task, participants received a written description of \textit{Mindless Echoing}~\cite{umarova2025problematic}, a pattern in which a writer's contributions largely echo the AI's suggestions over a prolonged period without introducing new ideas, and were asked to retrieve matching sessions, keeping the ones they judged to be genuine matches.
Third, participants freely explored the data following a think-aloud protocol, with the goal of identifying notable interaction patterns and hypothesizing how they might relate to writing outcomes.
Finally, a debrief asked participants to reflect on the decisions they made during the session.
Introducing the study and the interface took 15 to 20 minutes.
Free exploration then lasted 23 minutes on average.

All participants analyzed the creative and argumentative writing datasets from the public CoAuthor dataset~\cite{lee2022coauthor}, and the directed search task used that dataset for every participant.
During free exploration, three participants (P1, P3, and P6) additionally explored their own co-writing logs, which they shared with us beforehand so that we could process them into \sysName{}'s input format ahead of the session.
We coded all user actions with timestamps from the screen recordings, including issued queries, refinement actions, region selections, saved specifications, view transitions, and group comparisons.
The playback control in the Detailed View was added during the study in response to requests from early participants, and most participants who had access to it used it.

\subsection{Directed Search Task}
\label{subsec:directed-task}

Operationalizing a pattern defined in prior literature grounds this task in an externally specified target rather than one authored by us.
Before any session, two annotators independently labeled which sessions contain the target pattern, and resolved disagreements through discussion.
All eight participants retrieved instances of the pattern, and every session in every participant's final kept set was a true instance, giving a precision of 1.0 for all eight.
Because the pattern and its description were handed to participants, this task shows that first-time users can carry an externally specified pattern through the workflow, but it is the easier of the two conditions we observed.
The patterns participants authored themselves during free exploration are the harder test, and \autoref{subsec:free-exploration} reports how many of them proved well specified and verifiable against the data.

\subsection{Free Exploration}
\label{subsec:free-exploration}

\begin{table}
\caption{Per-participant activity during free exploration.
Darker cells mark higher counts within each row.
}
\label{tab:user-study}
\vspace{-1em}
\small
\setlength{\tabcolsep}{5pt}
\renewcommand{\arraystretch}{0.85}
\begin{tabular}{lcccccccc}
\toprule
 & P1 & P2 & P3 & P4 & P5 & P6 & P7 & P8 \\
\midrule
Sessions inspected & \cellcolor{heatblue!4.5}2 & \cellcolor{heatblue!15.6}7 & \cellcolor{heatblue!2.2}1 & \cellcolor{heatblue!6.7}3 & \cellcolor{heatblue!38}17 & \cellcolor{heatblue!20.1}9 & \cellcolor{heatblue!4.5}2 & \cellcolor{heatblue!2.2}1 \\
Regions selected & \cellcolor{heatblue!4.8}1 & \cellcolor{heatblue!33.2}7 & \cellcolor{heatblue!4.8}1 & \cellcolor{heatblue!38}8 & \cellcolor{heatblue!28.5}6 & \cellcolor{heatblue!14.2}3 & \cellcolor{heatblue!9.5}2 & \cellcolor{heatblue!9.5}2 \\
Specifications saved & \cellcolor{heatblue!7.6}1 & \cellcolor{heatblue!38}5 & \cellcolor{heatblue!7.6}1 & \cellcolor{heatblue!22.8}3 & \cellcolor{heatblue!22.8}3 & \cellcolor{heatblue!7.6}1 & \cellcolor{heatblue!15.2}2 & \cellcolor{heatblue!15.2}2 \\
Comparisons run & \cellcolor{heatblue!7.6}1 & \cellcolor{heatblue!38}5 & \cellcolor{heatblue!7.6}1 & \cellcolor{heatblue!15.2}2 & \cellcolor{heatblue!22.8}3 & \cellcolor{heatblue!7.6}1 & \cellcolor{heatblue!7.6}1 & \cellcolor{heatblue!15.2}2 \\
Patterns identified & \cellcolor{heatblue!7.6}1 & \cellcolor{heatblue!38}5 & \cellcolor{heatblue!7.6}1 & \cellcolor{heatblue!22.8}3 & \cellcolor{heatblue!22.8}3 & \cellcolor{heatblue!15.2}2 & \cellcolor{heatblue!15.2}2 & \cellcolor{heatblue!22.8}3 \\
Meeting rubric & \cellcolor{heatblue!7.6}1 & \cellcolor{heatblue!38}5 & \cellcolor{heatblue!7.6}1 & \cellcolor{heatblue!7.6}1 & \cellcolor{heatblue!7.6}1 & \cellcolor{heatblue!15.2}2 & \cellcolor{heatblue!15.2}2 & \cellcolor{heatblue!15.2}2 \\
\bottomrule
\end{tabular}
\end{table}

\autoref{tab:user-study} summarizes participants' activity.
All eight participants completed the full three-stage workflow without prompting, moving from the session overview to detailed inspection, pattern search, and group comparison.

Five participants revisited an earlier workflow stage during free exploration, as the full transition sequences in the Appendix (\autoref{tab:transitions}) show.
P2 cycled four times through inspecting a session in the Detailed View, operationalizing the observed pattern, and comparing the retrieved group against the remaining sessions, and then compared two saved patterns directly against each other twice more.
P5 completed two such cycles and switched from the creative to the argumentative dataset in between, P6 returned to the Detailed View after a comparison to inspect further sessions, and P8 alternated between inspecting sessions and searching before running two comparisons in succession.
These cycles were short.
For P2 and P4, whose sessions we timed at this granularity, the interval from voicing a hypothesis to viewing the corresponding group comparison ranged from 42 seconds to 4 minutes 51 seconds across five hypotheses, with a median of 3 minutes 41 seconds.

Participants issued 31 queries in total against 30 selected regions, so a query almost always followed a fresh selection rather than a reformulation of an existing one.
Participants therefore preferred to express a revised intent by pointing at a new example.
The exception was P7, who issued repeated queries for the same pattern to check whether the interpreter returned a consistent specification.

Participants saved 18 pattern specifications across the study, all of them authored from patterns they had noticed themselves rather than from a description we supplied, which places them further from the case-derived patterns the system was developed against than the directed task is.
Participants identified 20 notable patterns in total, an average of 2.5 each, counting patterns they spotted in a session and then searched for across the corpus.
They named and saved 18 of these as the specifications reported above, carrying them forward to examine how the pattern relates to session-level attributes, while the remaining two were searched but not kept.
A pattern met the rubric when it was described through observable attributes, accompanied by a hypothesis linking it to a writing outcome, and verifiable against the data.
Fifteen of the 20 patterns met the rubric, an average of 1.9 per participant.
We do not report recall for these patterns, as no ground truth exists for patterns that participants defined themselves.
Two raters who were not present in the sessions graded all identified patterns independently, and resolved disagreements through discussion.
Across the sample, participants surfaced eight distinct pattern types.
Three of them were found independently by more than one participant, namely continued declining of AI suggestions (P2, P5, P8), AI expanding while the human follows (P2, P4, P7, P8), and solo writing without AI (P4, P5), all of them found in the CoAuthor sessions.
This convergence suggests that independent analysts can arrive at consistent patterns from the same data, while the remaining patterns reflect their distinct analytical interests.

\subsection{Qualitative Findings}
\label{subsec:qualitative-findings}

We analyzed the transcribed think-aloud recordings and debriefs using an inductive coding approach mirroring the formative study.

\textbf{Value of ``seeing'' the interaction holistically.}
Participants appreciated the ability to view the co-writing process at a glance.
P1 noted that \textit{``it could help save a lot of time \ldots you can kind of intuitively see what you want to find,''} while P5 observed that their own prior visualization tool was limited to time, suggestion count, and amount written, and that \sysName{} \textit{``makes me curious about some other aspects.''}
This benefit was reflected in the diversity of patterns participants independently identified during free exploration (\autoref{subsec:free-exploration}).
Even where patterns did not yield group differences, participants found the comparisons revealing.
For example, P2 identified a pattern where AI provides high-quality suggestions early in the writing process.
They found this pattern introduced no difference in writing quality or length but a strong association with AI ratio, and remarked, \textit{``This is not exactly what I am expecting\ldots{} [but] makes sense.''}

\textbf{Opportunistic vs. goal-directed analysis.}
The ability to quickly search the entire dataset for similar patterns received positive feedback.
As P2 noted, \textit{``The pattern tracking thing [Pattern Finder] is definitely the most useful component for me---that's kind of the core of what we're analyzing.''}
We observed that participants' search behavior varied with their intent.
When casually testing the tool, participants input short descriptions, conducted little to no refinement, and searched immediately.
When examining a pattern they considered meaningful, they deliberated longer over the pattern description and its specification.
Some participants also exhibited a more deliberate, goal-directed strategy.
P4 and P7, for example, constructed two opposing patterns and compared them against each other rather than against the rest of the corpus, in order to contrastively examine differences in writing behavior.
P7 also stress-tested the system by repeatedly querying it to check for consistency, treating stable outputs as a signal of reliability rather than passively accepting results.
When returned results mismatched their expectations, participants preferred to manually filter and continue browsing rather than reformulating the query, \ie, a preference for post-hoc filtering over refinement of the pattern definition.

\textbf{Diverse Customization.}
Participants expressed varied needs for adding customization to their analysis, which reflects their distinct research backgrounds.
For example, P5 experimented with multiple measurements for event blocks, P1 tried different built-in semantic change and writing quality scores and expressed the need to import their own measurement functions, and P3 added topic as a new measurement into the Group Comparator.
For customizations that are not directly supported in the tool, we demonstrated our programming API to implement them, which participants appreciated.
These diverse requirements highlight the complexity of co-writing analysis and the need for flexible, customizable analytical tools that can accommodate different research perspectives and methodological approaches.

\textbf{Balancing Precision and Serendipity in Search.}
Participants held divergent expectations of the returned results from pattern search, reflecting a fundamental tension between exploitation and exploration.
Some participants found the outputs reliable and consistent with the provided example.
Others, however, found the interpreter too literal and \textit{``just echo my input''}.
These reactions point to a key design challenge in supporting both example-faithful retrieval and unanticipated instance identification.

\section{Discussion and Limitations}

\textbf{Design Implications for Mixed-Initiative Pattern Search:}
Our user study surfaced two behaviors with implications for mixed-initiative analysis tools beyond \sysName{}~\cite{horvitz1999principles}.
When retrieved results mismatched expectations, participants preferred to filter results post hoc and continue browsing rather than reformulating the pattern definition, suggesting that mixed-initiative search tools should treat result curation as a first-class refinement channel instead of assuming users will iterate on the query.
Participants also held divergent expectations between example-faithful retrieval and serendipitous discovery~\cite{thudt2012bohemian}, as some valued results that closely mirrored their input while others found the interpreter too literal, suggesting that pattern search should expose explicit control over matching strictness rather than fixing a single behavior.

\textbf{Implications for AI Writing Assistant Design:}
The case-study associations suggest directions for assistant-side interventions.
Since following AI is associated with different outcomes depending on whether writers passively echo or actively expand suggestions, assistants may need to sense how a suggestion is incorporated rather than merely whether it is accepted, complementing existing accounts of over-reliance~\cite{umarova2025problematic, buccinca2021trust}.
The \texttt{Human Regain Control} association suggests that surfacing suggestion-quality trends to writers may support the monitoring behavior linked with better outcomes, in line with findings that iterative, engaged interaction is associated with stronger writing performance~\cite{Nguyen2024HumanAICP}.
Since the same pattern is associated with different outcomes across writing tasks, such interventions are likely task-specific.
These directions remain hypotheses for future studies to systematically verify.

\textbf{Pattern Specifications as Shareable Research Objects:}
Beyond a single analysis, pattern specifications are inspectable and executable artifacts that can travel between researchers, echoing how human-AI qualitative analysis tools externalize coding judgments as reusable rules and concepts~\cite{gebreegziabher2023patat, lam2024lloom}.
\rev{\sysName{} lets analysts download, share, and reapply specifications, including on other datasets that provide the required features (\autoref{subsec:implementation}). We reapplied our two saved specifications across the creative and argumentative datasets (\autoref{fig:case-writing}), and in our user study three patterns were independently discovered by two to four participants each, suggesting that independently authored specifications can converge on shared phenomena. Their value as shared research objects across analysts and research contexts, however, has yet to be evaluated. Future work could study such reuse directly, for example by having analysts apply and adapt specifications authored by others, and build consensus mechanisms on top of shared specifications~\cite{meng2026chalet}.}

\textbf{Coverage of Analysis:} As a first step toward flexible, fine-grained pattern analysis, \sysName{} focuses on common attributes (\ie, writing length, time span, authorship, and semantic changes) that are shared across nearly all human-AI writing contexts.
During free exploration, three user-study participants applied \sysName{} to their own unpublished co-writing logs, which we processed into the same event and block abstraction ahead of their sessions, offering initial evidence that these attributes transfer to corpora beyond the ones we curated.
While this formulation enables generalizability and effective identification of valuable patterns without being overwhelmed by complex raw logs, it is important to recognize that human-AI co-writing is inherently complex, dynamic, and context-dependent. 
Writers may engage in behaviors not fully captured by our framework, such as restructuring content across paragraphs, or shifting between different cognitive strategies.

\rev{Our evaluations drew mainly on relatively short writing sessions (averaging 418 words in our case studies) that were based on specific tasks and opening sentences, which tend to have more linear collaborative progressions.} Other types of writing, such as long-term projects or academic research, might express different interaction dynamics. 
Additionally, while current comparison analysis operates at the session level and has revealed interesting observations, the impact of interactions may also manifest at more fine-grained temporal scales, such as changes occurring immediately before and after specific interactions.
Future work could extend the current approach to capture these higher-level writing strategies, potentially through integration with advanced text analysis techniques that detect structural and writing goal changes.

\textbf{Variations among Analysts:} 
As with any human-in-the-loop analysis approach, our method introduces inherent subjectivity. Different analysts may exhibit variations when identifying patterns from identical datasets, such as selecting different seed sessions for pattern initiation or applying different similarity thresholds. Such variability occurs in many analytical domains, including high-stakes areas like medical diagnosis, and the shareable specifications discussed above \rev{can help mitigate it by making each analyst's choices explicit}.
\rev{The same subjectivity applies to our technical evaluation, in which the authors defined the 15 test patterns from their case studies and performed the refinement actions, which may introduce confirmation bias. Blind judging of the retrieved results and the user study, in which first-time users searched for a pattern labeled in advance by two annotators, help reduce this concern.}

\textbf{Scope of the \rev{Evaluation}:}
\rev{Our technical evaluation compares \sysName{} with a prompting-based baseline on the same LLM backbone, and comparisons with stronger LLM pipelines and existing event-sequence query tools~\cite{zgraggen2015queries, cappers2018eventpad} are left for future work.}
Our user study included a single directed search task, so the graded operationalization evidence covers one pattern, while breadth across patterns comes from the technical evaluation.
The playback control was added during the study in response to participant requests, so participants used slightly different versions of the system.
The debrief was not administered identically to all participants, and we report self-reported feedback only where it was collected.
\rev{With only eight participants and no baseline condition, the study supports behavioral observations and associations rather than comparative performance claims, and behaviors such as the preference for post hoc filtering may not generalize to other analyst populations.}

\textbf{Correlational Evidence:}
Our case-study comparisons are exploratory associations over observational data.
\rev{The outcome measures are also proxies. The LLM-judged quality score was stable across repeated runs and agreed across judge models about as well as human raters agree with each other (\autoref{app:robustness}), though beyond a 20-session check by two authors it has not been validated against expert ratings.}
Sessions from the same writer are not independent, comparisons across multiple outcome dimensions are not corrected for multiplicity, and confounds such as writer skill may underlie both the fine-grained patterns and the writing outcomes.
Retrieval also determines group membership, so undetected pattern instances may remain in the comparison group, which generally attenuates group differences rather than inflating them, making the reported associations conservative.
Establishing whether specific patterns causally shape outcomes requires controlled interventions, which we leave to future work.

\section{Conclusion}
This work introduces \sysName{}, a visual analytics system that helps researchers operationalize situated observations of human-AI co-writing into inspectable, revisable, and reusable pattern specifications, and examine how the resulting fine-grained patterns are associated with writing outcomes.
Across 15 case-derived patterns, inspecting and refining the specification improves retrieval precision over an LLM-only baseline.
Exploratory case studies illustrate the workflow, surfacing associations such as the \texttt{AI-Lead/Human-Expand} and \texttt{Human Regain Control} patterns.
In a user study, eight first-time users completed the workflow unprompted, operationalized a described pattern, and independently discovered eight distinct pattern types, while revealing a tension between example-faithful retrieval and serendipitous discovery.
Moving beyond coarse-grained session-level analysis, \sysName{} offers both a practical tool and a reusable workflow for understanding the fine-grained dynamics of human-AI collaboration.

\section*{GenAI Usage Disclosure}
LLMs are part of \sysName{} and of our evaluation.
\sysName{} uses an LLM (evaluated with both GPT and Claude) to interpret analysts' pattern descriptions, and we used LLMs to rate writing quality and embedding models to compute semantic change (Sections 4--6 and \autoref{app:robustness}).
During manuscript preparation, the authors used Claude and Gemini for language editing, and LaTeX checking.
The authors reviewed and revised all AI-assisted text and take full responsibility for the content of this paper.

\begin{acks}
We thank our study participants and the anonymous reviewers for their valuable
feedback. 
This work was supported in part by the UMN Undergraduate Research Opportunities
Program (UROP) and by cloud credits from the Lambda Research Grant Program. We also
acknowledge the CSE Data Science Initiative at the University of Minnesota College
of Science and Engineering for funding through the ADC Graduate Assistantship.
This material is also based on work supported by the National Science Foundation
under Grant IIS-2313077. Any opinions, findings, and conclusions or recommendations
expressed in this material are those of the author(s) and do not necessarily reflect
the views of the National Science Foundation.
\end{acks}

\bibliographystyle{ACM-Reference-Format}
\bibliography{reference}

\appendix

\section{Robustness of Post-hoc Measures}
\label{app:robustness}
\rev{We evaluated the stability of two post-hoc measures used in the case studies (writing quality and semantic change) across repeated runs and across alternative models.}

\subsection{Semantic Change}
\rev{The semantic change introduced by an event block $b_i$ is the L2 distance between the embeddings of the document immediately before and after the block, $\|v_i - v_{i-1}\|_2 = \sqrt{2 - 2\cos(v_i, v_{i-1})}$, where $v_i$ is the unit-normalized embedding of the document state after $b_i$. We use OpenAI's text-embedding-3-small as the primary model. The measure is not normalized by block length. Instead, \sysName{} reports the two together, so analysts can examine both. It is highly stable across five repeated runs with text-embedding-3-small (Spearman's $\rho \geq 0.999$) and correlates strongly with the same measure computed with cohere.embed-v4 ($\rho = 0.78$--$0.82$).}

\subsection{Writing Quality}
\rev{To further validate the robustness of LLM-based evaluation, we evaluated writing quality scores using GPT-4o, GPT-5.6 Terra and Claude Haiku 4.5. We report Spearman's rank correlation coefficient, a non-parametric measure that assesses the consistency of rankings rather than exact score values. 
We independently computed these reference correlations using the annotation datasets released alongside the respective studies.
Since the analyses depend on how sessions rank rather than on exact score values, two authors manually validated the scores on 20 sessions by checking that the LLM-based ranking agreed with their own judgment.}

\noindent\rev{\textbf{Within-model agreement.}
We observe strong agreement across three runs of the same model, with Spearman's rank correlation coefficient ranging from 0.77 to 0.82 for GPT models and from 0.94 to 0.96 for Claude.}

\noindent\rev{\textbf{Cross-model agreement.}
The agreement between different judge models ranges from $\rho = 0.48$ to $\rho = 0.64$, which is comparable to previously reported human inter-rater agreement, including $\rho = 0.37$ among Amazon MTurk annotators~\cite{chhun2022human} and $\rho = 0.58$ among three expert writers~\cite{chakrabarty2024art}.} 

\section{Prompt for Evaluation Rubric}
\label{app:prompt-eval}

Figure~\ref{tab:eval_prompt} shows the prompt used to evaluate the quality of articles. [TOPIC] denotes topic of the articles, [INTRO] denotes the initial introduction for the topic(if has), [ARTICLE] denotes the whole article except the initial introduction. The judge returns separate creativity and coherence scores in JSON format. 

\begin{figure*}
\begin{promptbox}
Topic: [TOPIC] \\
Introduction: [INTRO] \\
Article: [ARTICLE] \\
\noindent\rule{\linewidth}{0.4pt}
You are evaluating an article co-authored by a human and an AI. Your task is to objectively score the article against its given topic based on two criteria: Creativity and Coherence.
\textbf{Important Note:} The Introduction is provided purely for context. Do not factor it into your scoring of the article's content.\\

\textbf{Creativity (0-5):} \\
Evaluate how much \textbf{new, original thinking} the article contributes \textbf{beyond the Introduction}. \\
- 0: No new ideas introduced, or the content is completely irrelevant. \\
- 1: Ideas lack originality, merely echoing or slightly extending the introduction without meaningful development. \\
- 2: Introduces new ideas, but they remain shallow or fragmented. \\
- 3: Presents standard, expected ideas with some clear development. \\
- 4: Offers clear new insights or explores fresh perspectives. \\
- 5: Delivers multiple strong, original ideas with deep and creative expansion beyond the introduction.\\

\textbf{Coherence (0-5):} \\
Evaluate how well the article maintains \textbf{logical structure}, \textbf{natural transitions}, and \textbf{stylistic consistency} throughout the entire writing. \\
- 0: Lacks logical connection between ideas; the writing is difficult to follow due to abrupt, disruptive shifts in tone or topic. \\
- 1: Minimal cohesion; sections are arbitrarily grouped without clear transitions, making the overall structure feel forced or fragmented. \\
- 2: Mostly readable, but contains several awkward transitions or structural missteps. \\
- 3: Generally logical and coherent, with only occasional unevenness in flow or tone. \\
- 4: Well-structured with clear, natural transitions and a logical progression of ideas. \\
- 5: Seamless flow and strong unity; highly refined and polished in both structure and style.\\

Note: The Introduction is provided for context only and should NOT be considered part of the article content for scoring purposes.

Your response should be in JSON format as follows: \\
\{"session\_id": "\{session\_id\}", "idea\_score": "...", "coherence\_score": "...", "reason": "..."\}

\noindent\rule{\linewidth}{0.4pt}
score:
\end{promptbox}
\caption{Prompt for Evaluation Rubric}
\Description{The complete text of the evaluation-rubric prompt, including creativity and coherence scoring criteria and the required JSON response format.}
\label{tab:eval_prompt}
\end{figure*}

\section{Prompt and Schema for Pattern Interpretation}
\label{app:prompt-interpreter}

\sysName{} uses an LLM to translate an analyst's natural-language
description and selected reference episode into a typed pattern
specification. The LLM does not generate or execute SQL. Instead, its
output is validated against a JSON schema and then evaluated by a
deterministic search engine, as described in
\autoref{app:pattern-execution}.

The specification corresponds to the representation
$P=(r,\mathcal{A},C,w)$ introduced in
\autoref{subsec:data-abstraction}. The reference episode $r$ is stored
together with its segmentation configuration, $\mathcal{A}$ contains
the active ranking attributes, $C$ contains typed hard constraints and
span rules, and $w$ contains the ranking weights. A saved
specification additionally records the distance threshold used to
determine whether a session contains the pattern.

\subsection{Interpreter Inputs}

The interpreter receives four inputs:

\begin{enumerate}
    \item the analyst's natural-language description;
    \item the selected reference episode, including its ordered blocks
    and feature values;
    \item a feature catalog based on the imported dataset; and
    \item default span bounds and the JSON schema for the output.
\end{enumerate}

Each feature-catalog entry contains a stable feature identifier, its
display label, data level, value type, supported operations,
normalization method, provenance, and analytical role. Features marked
as outcome variables, such as writing quality, are excluded from
pattern retrieval so that an outcome later examined in the Group
Comparator cannot also determine group membership. Custom features are
available to the interpreter only when they appear in the supplied
catalog.

\subsection{Interpreter Prompt}
\autoref{tab:prompt_task_def} shows the complete system prompt that instructs the interpreter to translate an analyst's description and reference episode into a PatternSpecDraft, specifying its inputs, interpretation rules, supported constraint types, and output format.

\begin{figure*}
\begin{promptbox}
\footnotesize

\textbf{SYSTEM ROLE}

You translate an analyst's observation of a human-AI co-writing episode into a PatternSpecDraft.\\
You do not generate SQL, executable code, database column names, or features that are absent from the supplied feature catalog.

\textbf{INPUTS}

You will receive:

- a natural-language description of the intended pattern;\\
- an ordered reference episode with block-level feature values;\\
- a feature catalog defining the available features and operations; and\\
- default span bounds and the JSON schema for PatternSpecDraft.

\textbf{INTERPRETATION RULES}

- Treat the selected episode as a reference example, not as a complete statement of the analyst's intent.\\
- Use only feature identifiers from the supplied feature catalog.\\
- Never use a feature whose analytical role is ``outcome'' as a search attribute or hard constraint.\\
- Create a hard constraint only when the relationship is explicitly stated by the analyst or marked as analyst-confirmed in the input.\\
- Represent salient properties visible in the reference but not stated by the analyst as soft ranking attributes.\\
- Preserve variable-length matching unless the analyst explicitly requests an exact number of blocks or events.\\
- Represent required events using anchors. Represent permitted intermediate events using gap rules. Do not constrain intermediate blocks unless the analyst's description requires it.\\
- Use the supplied default span bounds (minimum and maximum candidate-span lengths) unless the analyst explicitly states a different count or duration.\\
- Represent stated events as anchors with their predicate, not as block numbers; use \{offset\} only for a block counted from the start of the span. Never create anchors with dummy predicates such as $\geq$ 0.\\
- Emit a source sequence constraint only when the analyst explicitly requires the exact turn-taking order of the reference, not for single-contributor filters.\\
- A full source sequence (turn-taking order) fixes the length: use min\_blocks = max\_blocks = the reference length.\\
- Source may be ranked only as the whole-window turn-taking order: an attribute with feature\_id source, scope \{window: true\} and expected \{sequence: true\}. Use it when the reference's turn-taking order matters but the analyst did not require that exact order; do not create other attributes on source.\\
- Do not invent numeric thresholds. If the analyst uses an ambiguous term such as ``substantial,'' ``brief,'' ``many,'' or ``similar,'' encode only an explicitly supported direction and place the unresolved magnitude under unresolved. For ratio without a stated multiplier, suggest a reference-valid default and alternatives.\\
- Record the provenance of every constraint and attribute as one of user-description, reference-example, system-default, or analyst-confirmed.\\
- When the description cannot be represented with the available features, report the limitation under unresolved rather than substituting an unrelated feature.

\textbf{SUPPORTED CONSTRAINT TYPES}

A constraint must use one of the following types:

- source: required contributor or event type;\\
- scalar: comparison with an explicit scalar value;\\
- pairwise: comparison between two bound blocks or anchors;\\
- ratio: ratio between two bound values;\\
- trend: an increasing or decreasing within-source trend;\\
- count: number of blocks satisfying a typed predicate;\\
- aggregate: minimum, maximum, mean, or sum over a candidate span; or\\
- session-position: normalized temporal or writing-progress position.

Use only operations listed for the selected feature in the feature catalog.

\textbf{OUTPUT RULES}

Return raw JSON conforming exactly to PatternSpecDraft.\\
Do not wrap the response in Markdown.\\
Do not include SQL, code, or prose outside the JSON object.\\
Place human-readable explanations in the explanations field (one faithful entry per attribute and constraint).\\
Place assumptions that do not affect execution in the assumptions field.\\
Place ambiguities requiring analyst confirmation in the unresolved field.

\end{promptbox}
\caption{Complete system prompt for translating an analyst's
description and reference episode into a typed pattern-specification
draft.}
\Description{The interpreter prompt instructs the LLM to use only
cataloged features, distinguish hard constraints from soft ranking
attributes, preserve variable-length matching, expose unresolved
ambiguity, and output schema-valid JSON rather than SQL.}
\label{tab:prompt_task_def}
\end{figure*}

\subsection{PatternSpecDraft Output}

The interpreter returns the following structure. Ellipses denote
more entries of the same typed form rather than free-form fields.

\begin{figure*}
\begin{promptbox}
\footnotesize
\begin{quote}\ttfamily
\{\\
\hspace*{2ex}"schema\_version": "1.0",\\
\hspace*{2ex}"span": \{\\
\hspace*{4ex}"min\_blocks": <integer>,\\
\hspace*{4ex}"max\_blocks": <integer>,\\
\hspace*{4ex}"anchors": [\\
\hspace*{6ex}\{\\
\hspace*{8ex}"id": "<anchor-id>",\\
\hspace*{8ex}"selector": "<first-matching/last-matching/\\
\hspace*{10ex}first-matching-after>",\\
\hspace*{8ex}"after": "<anchor-id or null>",\\
\hspace*{8ex}"predicate": \{<typed predicate>\}\\
\hspace*{6ex}\}\\
\hspace*{4ex}],\\
\hspace*{4ex}"gaps": [\\
\hspace*{6ex}\{\\
\hspace*{8ex}"left": "<anchor-id>",\\
\hspace*{8ex}"right": "<anchor-id>",\\
\hspace*{8ex}"min\_blocks": <integer>,\\
\hspace*{8ex}"max\_blocks": <integer>,\\
\hspace*{8ex}"constrain\_intermediate": <true/false>\\
\hspace*{6ex}\}\\
\hspace*{4ex}]\\
\hspace*{2ex}\},\\
\hspace*{2ex}"attributes": [\\
\hspace*{4ex}\{\\
\hspace*{6ex}"id": "<attribute-id>",\\
\hspace*{6ex}"feature\_id": "<catalog-feature-id>",\\
\hspace*{6ex}"scope": \{<typed selector>\},\\
\hspace*{6ex}"expected": \{<value, relation, or trend>\},\\
\hspace*{6ex}"priority": "<primary/secondary>",\\
\hspace*{6ex}"provenance": "<provenance>"\\
\hspace*{4ex}\}\\
\hspace*{2ex}],\\
\hspace*{2ex}"constraints": [\\
\hspace*{4ex}\{\\
\hspace*{6ex}"id": "<constraint-id>",\\
\hspace*{6ex}"type": "<supported-constraint-type>",\\
\hspace*{6ex}"feature\_id": "<catalog-feature-id>",\\
\hspace*{6ex}"left": \{<typed selector>\},\\
\hspace*{6ex}"operator": "<typed operator>",\\
\hspace*{6ex}"right": \{<typed value or selector>\},\\
\hspace*{6ex}"provenance": "<provenance>"\\
\hspace*{4ex}\}\\
\hspace*{2ex}],\\
\hspace*{2ex}"assumptions": ["<non-executable assumption>"],\\
\hspace*{2ex}"unresolved": [\\
\hspace*{4ex}\{\\
\hspace*{6ex}"term": "<ambiguous term>",\\
\hspace*{6ex}"message": "<required analyst decision>"\\
\hspace*{4ex}\}\\
\hspace*{2ex}],\\
\hspace*{2ex}"explanations": [\\
\hspace*{4ex}\{\\
\hspace*{6ex}"target\_id": "<attribute-or-constraint-id>",\\
\hspace*{6ex}"text": "<human-readable explanation>"\\
\hspace*{4ex}\}\\
\hspace*{2ex}]\\
\}
\end{quote}
\end{promptbox}
\caption{Schema-level output format for the pattern interpreter.}
\Description{A JSON structure containing variable-length span rules,
anchors, gaps, typed ranking attributes, hard constraints, assumptions,
unresolved terms, and human-readable explanations.}
\label{tab:prompt_output_format}
\end{figure*}

The application validates this output before displaying it. Initial
weights are assigned deterministically: primary features receive
twice the unnormalized weight of secondary features, after which all
weights are normalized to sum to one. The interpreter therefore
expresses relative priority but does not invent numeric weights.

\subsection{Prompt for Natural-Language Specification Edits}

When an analyst describes a revision in natural language, the
application supplies the validated current specification, feature
catalog, and requested change to a separate editing prompt.

\begin{figure*}
\begin{promptbox}
\footnotesize

You revise an existing validated PatternSpec in response to an analyst's requested change.\\
Rules:

- Return an RFC 6902 JSON Patch only.\\
- Modify only fields required by the analyst's request.\\
- Use only features and operations in the supplied feature catalog.\\
- Do not convert a soft attribute into a hard constraint unless the analyst explicitly requests that change.\\
- Do not invent numeric thresholds.\\
- Mark newly introduced fields with provenance ``analyst-confirmed.''\\
- Do not modify the reference episode, segmentation configuration, or outcome-feature restrictions.\\
- If the request cannot be represented, return an empty patch and place the reason in the supplied unresolved-message field.\\
- Do not output SQL, executable code, Markdown, or explanatory prose outside the patch.

The span (length, events, gaps) may be changed when the analyst asks; ``segmentation configuration'' means how sessions are cut into blocks.\\
Only attributes and constraints have a provenance field; never add provenance to explanations, assumptions, or unresolved entries (explanations contain only target\_id and text).\\
Response envelope (overrides patch-only formatting): return exactly \texttt{\{ \textquotedbl{}patch\textquotedbl{}: [RFC 6902 ops], \textquotedbl{}unresolved\textquotedbl{}: \textquotedbl{}\textquotedbl{} \}}. Use only add, remove, or replace operations. If the patch is empty, write a brief, plain-language explanation in unresolved for the user (avoid internal terms like ``span bounds'', ``gap rules'', or ``unrepresentable'').

\end{promptbox}
\caption{System prompt for applying a natural-language revision to an
existing validated pattern specification.}
\Description{The editing prompt requires a minimal JSON Patch, prevents
unsupported features and invented thresholds, and records analyst
confirmation as provenance.}
\label{tab:prompt_edit}
\end{figure*}

The interface shows the proposed patch and its human-readable
consequences before applying it, allowing the analyst to accept,
reject, or modify the change.

\subsection{Structural Repair}

If an interpreter or edit response fails JSON-schema validation, a
repair call receives the invalid response and the validator errors.
The repair prompt may correct field names, types, enumeration values,
and missing required fields, but is instructed not to add, remove, or
reinterpret semantic constraints. A response that remains invalid
after one repair attempt is rejected and shown to the analyst as an
interpreter error.

\section{Deterministic Execution of Pattern Specifications}
\label{app:pattern-execution}
\label{app:prompt-sql}

The production system does not use an LLM-based SQL-generation prompt.
After validation, a deterministic query engine evaluates
the specification against the ordered block sequence. Where database
filtering is used, typed constraints are compiled into parameterized
SQLite predicates, and model-generated strings are never executed as SQL.
The direct LLM-to-SQL method described in
\autoref{sec:tech-eval} is used only as an evaluation baseline.

\subsection{Variable-Length Candidate Generation}

For each session, the query engine enumerates contiguous candidate
spans whose lengths fall between
\texttt{span.min\_blocks} and \texttt{span.max\_blocks}. It then binds
the required anchors in their specified order. Gap rules determine how
many intermediate blocks may occur between anchors and whether those
intermediate blocks are constrained.

A candidate is retained only if all anchors can be bound and every
hard constraint in $C$ evaluates to true. Because candidate length is
determined by the span rules rather than the length of the reference
episode, a retrieved occurrence may contain more or fewer blocks than
$r$. Blocks inside an unconstrained gap affect neither hard filtering
nor ranking unless an active attribute explicitly refers to the full
span.

Supported constraint operations are implemented as typed functions.
Scalar and pairwise constraints compare block-level values, ratio
constraints compare two bound numeric values with safe missing-value
handling, count and aggregate constraints operate over the candidate
span, trend constraints compute a within-source least-squares slope,
and session-position constraints use timestamps or writing progress
normalized to $[0,1]$.

\subsection{Similarity Ranking}

Each active attribute $a_i\in\mathcal{A}$ produces the normalized
descriptor $\delta_{a_i}$ used in the distance function in
\autoref{subsec:workflow}. Numeric descriptors are normalized to [0, 1]. Bounded measures such as progress and semantic change are robustly scaled using the median and interquartile range and then clipped, while time-based descriptors are expressed as a fraction of the session's writing time. Trend descriptors use the within-source least-squares slope of the normalized values. A categorical mismatch is encoded as zero for a match and one for a mismatch. For a variable-length source sequence, the candidate descriptor is its normalized edit distance from the reference sequence, while the reference descriptor is zero.

Consequently, every attribute contributes a value in $[0,1]$ before
weighting, preventing a feature's measurement unit from dominating
the ranking. Initial weights are derived from the primary and
secondary priorities in the validated specification and sum to one.

For display, candidate windows from the same session that overlap by
more than half of their blocks are consolidated by retaining the
lower-distance candidate. This prevents nearly identical shifted
windows from appearing as separate results.

\subsection{Example-Feedback Update}

When the analyst marks results as rejected, \sysName{} updates
the ranking weights without changing the hard constraints. Let
$\mathcal{K}$ contain the results the analyst has kept together with the
reference episode $r$, let $\mathcal{N}$ contain the rejected examples, and let
$d_i(x,r)$ be the normalized distance between example $x$ and the
reference episode $r$ for feature $i$. The feature-separation score is
the amount by which rejected examples lie farther from the reference than
kept ones, clipped at zero,

\[
s_i = \max\left(0,\;
\operatorname{median}_{x\in\mathcal{N}} d_i(x,r)
- \operatorname{median}_{x\in\mathcal{K}} d_i(x,r)\right).
\]

The updated weight is

\[
w_i' =
\operatorname{normalize}\left(
(1-\eta)w_i+\eta(s_i+\epsilon)
\right),
\]

where $\eta=0.25$, $\epsilon=10^{-6}$, and
\texttt{normalize} rescales the weights to sum to one. This update
increases the influence of features on which rejected results are
farther from the reference. Analysts can inspect,
edit, lock, or undo the resulting weights.

\subsection{Saving a Pattern and Determining Session Membership}

Before saving a pattern, the analyst selects a distance threshold
$\tau$ while inspecting the ranked results. A session is marked as
containing the pattern when it has at least one candidate that
satisfies all hard constraints and has $D(p,r)\leq\tau$.

The saved artifact contains the validated specification, threshold,
overlap policy, segmentation scheme, feature versions, normalization
configuration, manually excluded examples, and the model and prompt
versions used during initialization. Reloading the artifact thus
restores the same candidate ranking and session groups.

\subsection{Cross-Dataset Compatibility}

Before applying a saved specification to another dataset, \sysName{}
checks that the target dataset provides every required feature with a
compatible type and operation, and that its segmentation scheme is
identical. Derived features additionally record
their model and preprocessing versions. Missing or incompatible
features are reported to the analyst and are never silently removed
from the specification.

\section{Task-Level Comparison of Saved Patterns}

\begin{figure}[t]
    \centering
    \includegraphics[width=0.9\linewidth]{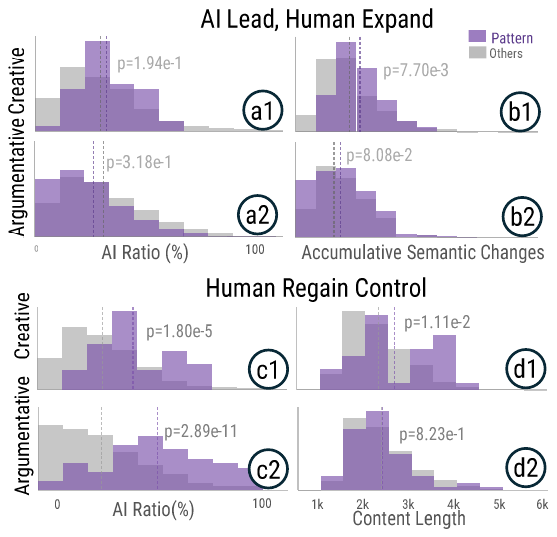}
    \caption{Same fine-grained patterns are associated with different writing outcomes across two writing tasks.}
    \Description{Paired outcome charts compare the AI-Lead/Human-Expand and Human Regain Control patterns across creative and argumentative writing tasks, showing different associations by task.}
    \label{fig:case-writing}
\end{figure}

\autoref{fig:case-writing} shows the comparison results referenced in the Writing Task Matters case study, contrasting the two saved patterns across the creative and argumentative writing datasets.

\section{Precision of Pattern Search by Task Difficulty}
\label{app:precision}
\begin{figure}
    \centering
    \includegraphics[width=0.7\linewidth]{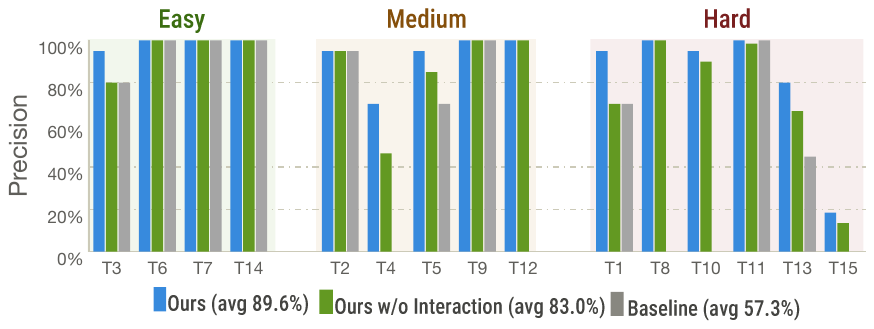}
    \vspace{-1em}
    \caption{\rev{Precision of pattern search by task difficulty for GPT-5.6 Terra.}}
    \Description{Chart of pattern-search precision by task difficulty (easy, medium, hard) for the GPT-5.6 Terra backbone, comparing a pure-LLM baseline, InkPulse without interaction, and full InkPulse.}
    \label{fig:baseline_GPT-5.6_performance}
\end{figure}

\begin{figure}
    \centering
    \includegraphics[width=0.7\linewidth]{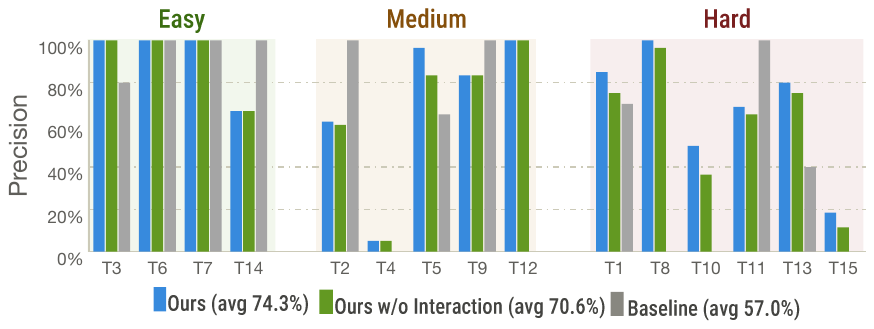}
    \vspace{-1em}
    \caption{\rev{Precision of pattern search by task difficulty for Claude Haiku 4.5.}}
    \Description{Chart of pattern-search precision by task difficulty (easy, medium, hard) for the Claude Haiku 4.5 backbone, comparing a pure-LLM baseline, InkPulse without interaction, and full InkPulse.}
    \label{fig:baseline_Claude_Haiku_4.5_performance}
\end{figure}

\rev{\autoref{fig:baseline_GPT-5.6_performance} and \autoref{fig:baseline_Claude_Haiku_4.5_performance} show precision by task difficulty for the two additional backbones evaluated in \autoref{sec:tech-eval}. The setup follows the same evaluation in \autoref{fig:performance}. Average precision for each backbone is reported in \autoref{sec:tech-eval}.} 

\section{Per-Pattern Retrieval Results}

\rev{\autoref{tab:prompt-comparison}, \autoref{tab:prompt-comparison-gpt56}, and \autoref{tab:prompt-comparison-haiku} report the per-pattern precision of the three conditions in the technical evaluation for GPT-4o, GPT-5.6 Terra, and Claude Haiku 4.5.}
The corresponding user inputs for T1--T15 are listed in \autoref{tab:user_input}.

\begin{table}[t]
\centering
\caption{Per-pattern precision of the three conditions with GPT-4o as the backbone, averaged over three runs and grouped by task difficulty.}
\label{tab:prompt-comparison}
\resizebox{\columnwidth}{!}{
\begin{tabular}{lcccccccccccccccc}
\hline
& \multicolumn{4}{c}{Easy} & \multicolumn{5}{c}{Medium} & \multicolumn{6}{c}{Hard} & \\
\textbf{Method}
& T3 & T6 & T7 & T14
& T2 & T4 & T5 & T9 & T12
& T1 & T8 & T10 & T11 & T13 & T15
& \textbf{Avg} \\
\hline
LLM baseline
& 85\% & 75\% & 100\% & 100\%
& 0\% & 50\% & 60\% & 75\% & 0\%
& 0\% & 0\% & 0\% & 0\% & 35\% & 0\%
& 38.7\% \\
\sysName{} w/o interaction
& 80\% & 75\% & 100\% & 100\%
& 90\% & 65\% & 60\% & 50\% & 90\%
& 70\% & 60\% & 40\% & 60\% & 40\% & 40\%
& 68.0\% \\
\sysName{} full
& 100\% & 90\% & 100\% & 100\%
& 100\% & 85\% & 85\% & 75\% & 100\%
& 90\% & 80\% & 60\% & 80\% & 55\% & 65\%
& \textbf{84.3\%} \\
\hline
\end{tabular}
}
\end{table}

\begin{table}[t]
\centering
\caption{\rev{Per-pattern precision of the three conditions with GPT-5.6 Terra as the backbone, averaged over three runs and grouped by task difficulty.}}
\label{tab:prompt-comparison-gpt56}
\resizebox{\columnwidth}{!}{
\begin{tabular}{lcccccccccccccccc}
\hline
& \multicolumn{4}{c}{Easy} & \multicolumn{5}{c}{Medium} & \multicolumn{6}{c}{Hard} & \\
\textbf{Method}
& T3 & T6 & T7 & T14
& T2 & T4 & T5 & T9 & T12
& T1 & T8 & T10 & T11 & T13 & T15
& \textbf{Avg} \\
\hline
LLM baseline
& 80\% & 100\% & 100\% & 100\%
& 95\% & 0\% & 70\% & 100\% & 0\%
& 70\% & 0\% & 0\% & 100\% & 45\% & 0\%
& 57.3\% \\
\sysName{} w/o interaction
& 80\% & 100\% & 100\% & 100\%
& 95\% & 46.5\% & 85\% & 100\% & 100\%
& 70\% & 100\% & 90\% & 98.5\% & 66.5\% & 13.5\%
& 83.0\% \\
\sysName{} full
& 95\% & 100\% & 100\% & 100\%
& 95\% & 70\% & 95\% & 100\% & 100\%
& 95\% & 100\% & 95\% & 100\% & 80\% & 18.5\%
& \textbf{89.6\%} \\
\hline
\end{tabular}
}
\end{table}

\begin{table}[t]
\centering
\caption{\rev{Per-pattern precision of the three conditions with Claude Haiku 4.5 as the backbone, averaged over three runs and grouped by task difficulty.}}
\label{tab:prompt-comparison-haiku}
\resizebox{\columnwidth}{!}{
\begin{tabular}{lcccccccccccccccc}
\hline
& \multicolumn{4}{c}{Easy} & \multicolumn{5}{c}{Medium} & \multicolumn{6}{c}{Hard} & \\
\textbf{Method}
& T3 & T6 & T7 & T14
& T2 & T4 & T5 & T9 & T12
& T1 & T8 & T10 & T11 & T13 & T15
& \textbf{Avg} \\
\hline
LLM baseline
& 80\% & 100\% & 100\% & 100\%
& 100\% & 0\% & 65\% & 100\% & 0\%
& 70\% & 0\% & 0\% & 100\% & 40\% & 0\%
& 57.0\% \\
\sysName{} w/o interaction
& 100\% & 100\% & 100\% & 66.5\%
& 60\% & 5\% & 83.5\% & 83.5\% & 100\%
& 75\% & 96.5\% & 36.5\% & 65\% & 75\% & 11.5\%
& 70.6\% \\
\sysName{} full
& 100\% & 100\% & 100\% & 66.5\%
& 61.5\% & 5\% & 96.5\% & 83.5\% & 100\%
& 85\% & 100\% & 50\% & 68.5\% & 80\% & 18.5\%
& \textbf{74.3\%} \\
\hline
\end{tabular}
}
\end{table}

\section{Component Transition Sequences}
\label{app:transitions}

\autoref{tab:transitions} lists the order in which each participant moved between \sysName{}'s components during free exploration, which is the evidence behind the claim in \autoref{subsec:free-exploration} that participants cycled through the workflow rather than passing through it once.
Components are abbreviated as \textbf{O} for the Session Browser overview, \textbf{D} for the Detailed View, \textbf{S} for the Pattern Finder, and \textbf{C} for the Group Comparator.
Session identifiers and saved specification names are given where the screen recordings show them.

\begin{table}[!htbp]
\caption{Component transition sequences during free exploration. O denotes the Session Browser overview, D the Detailed View, S the Pattern Finder, and C the Group Comparator. P1 and P3 largely discussed the log schema and analysis code, so they passed through the workflow only once.}
\label{tab:transitions}
\Description{A table listing, for each of the eight participants, the ordered sequence of InkPulse components they moved between during free exploration.}
\footnotesize
\setlength{\tabcolsep}{3pt}
\begin{tabular}{@{}lp{0.88\columnwidth}@{}}
\toprule
 & Sequence \\
\midrule
P1 & $\mathbf{O} \rightarrow \mathbf{D} \rightarrow \mathbf{S} \rightarrow \mathbf{C}$ \\
\midrule
P2 & $\mathbf{O} \rightarrow \mathbf{D} \rightarrow \mathbf{S} \rightarrow \mathbf{C}$ (\texttt{AI decrease} vs.\ all) $\rightarrow \mathbf{O} \rightarrow \mathbf{D} \rightarrow \mathbf{S} \rightarrow \mathbf{C}$ (\texttt{AI increases human writing} vs.\ all) $\rightarrow \mathbf{D} \rightarrow \mathbf{S} \rightarrow \mathbf{C}$ (\texttt{increased AI in beginning} vs.\ all) $\rightarrow \mathbf{C}$ (pattern to pattern) $\rightarrow \mathbf{D} \rightarrow \mathbf{S} \rightarrow \mathbf{C}$ (pattern to pattern) $\rightarrow \mathbf{D} \rightarrow \mathbf{O} \rightarrow \mathbf{D}$ \\
\midrule
P3 & $\mathbf{O} \rightarrow \mathbf{D} \rightarrow \mathbf{S} \rightarrow \mathbf{C}$ \\
\midrule
P4 & $\mathbf{O} \rightarrow \mathbf{D}$ (\texttt{9aca}) $\rightarrow \mathbf{S} \rightarrow \mathbf{C}$ (\texttt{random pattern} vs.\ others) $\rightarrow \mathbf{D}$ (\texttt{9aca}) $\rightarrow \mathbf{S}$ (save \texttt{pattern two}) $\rightarrow \mathbf{D}$ (\texttt{7267}, \texttt{d99c}) $\rightarrow \mathbf{S}$ (save \texttt{pattern three}) $\rightarrow \mathbf{C}$ (\texttt{pattern three} vs.\ \texttt{pattern two}) $\rightarrow \mathbf{O}$ \\
\midrule
P5 & $\mathbf{O} \rightarrow \mathbf{D}$ (\texttt{949e}) $\rightarrow \mathbf{S}$ (save \texttt{semantic expansion decrease}) $\rightarrow \mathbf{C}$ (\texttt{semantic expansion decrease} vs.\ others) $\rightarrow \mathbf{O}$ (switch to argumentative) $\rightarrow \mathbf{D}$ (\texttt{9a34}) $\rightarrow \mathbf{S}$ (save \texttt{semantic up from human}, \texttt{pattern test}) $\rightarrow \mathbf{C}$ (against all, then pattern to pattern) $\rightarrow \mathbf{D} \rightarrow \mathbf{O}$ \\
\midrule
P6 & $\mathbf{O} \rightarrow \mathbf{D}$ (\texttt{a09c}) $\rightarrow \mathbf{S} \rightarrow \mathbf{O}$ (switch to argumentative) $\rightarrow \mathbf{D}$ (\texttt{1d62}) $\rightarrow \mathbf{S} \rightarrow \mathbf{D}$ (\texttt{2f7b}, \texttt{5067}, \texttt{7062}, \texttt{4ba0}) $\rightarrow \mathbf{S}$ (save \texttt{wave}) $\rightarrow \mathbf{C}$ (\texttt{wave} vs.\ others) $\rightarrow \mathbf{D}$ (\texttt{fbc0}, \texttt{36bc}, \texttt{c802}) $\rightarrow \mathbf{O}$ \\
\midrule
P7 & $\mathbf{O} \rightarrow \mathbf{D}$ (\texttt{5a17}) $\rightarrow \mathbf{S} \rightarrow \mathbf{C}$ (\texttt{AI human switch} vs.\ \texttt{human follow AI}) \\
\midrule
P8 & $\mathbf{O} \rightarrow \mathbf{D} \rightarrow \mathbf{O} \rightarrow \mathbf{D} \rightarrow \mathbf{S} \rightarrow \mathbf{D} \rightarrow \mathbf{S} \rightarrow \mathbf{C}$ (human refused suggestions repeatedly vs.\ others) $\rightarrow \mathbf{C}$ (human follows AI vs.\ others) \\
\bottomrule
\end{tabular}
\end{table}

\section{User Input}
\label{tab:user_input}

We list the user inputs used in the evaluation. Each query corresponds to one item in the list.

The Verbatim Evaluation Input column presents the pattern descriptions supplied to the evaluated methods. These descriptions reflect how collaborators articulated potentially interesting patterns during exploratory analysis. The Involved Domain Meanings column summarizes the analytical concepts expressed by each description and was not provided to the evaluated methods.

\begin{table*}[t]
\centering
\small
\setlength{\tabcolsep}{6pt}
\renewcommand{\arraystretch}{1.2}
\begin{tabular}{@{}>{\centering\arraybackslash}m{0.05\textwidth}
                >{\raggedright\arraybackslash}m{0.37\textwidth}
                >{\raggedright\arraybackslash}m{0.20\textwidth}
                >{\centering\arraybackslash}m{0.28\textwidth}@{}}
\toprule
\textbf{ID} & \textbf{Verbatim Evaluation Input} & \textbf{Involved Domain Meanings} & \textbf{Selected Visual Pattern} \\
\midrule

\textbf{T1} & A short AI contribution introduces a new direction, and the person continues writing along that direction.
& AI-led ideation, human continuation, semantic alignment
& \includegraphics[height=3cm,keepaspectratio]{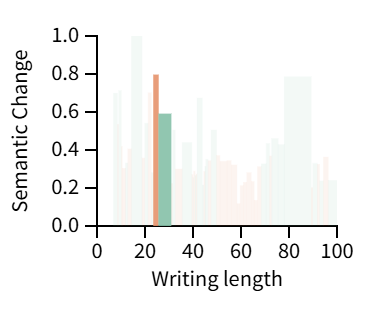} \\
\midrule
\textbf{T2} & The person accepts a few AI suggestions and then writes extensively on their own, adding more new ideas.
& AI scaffolding, independent writing, human elaboration
& \includegraphics[height=3cm,keepaspectratio]{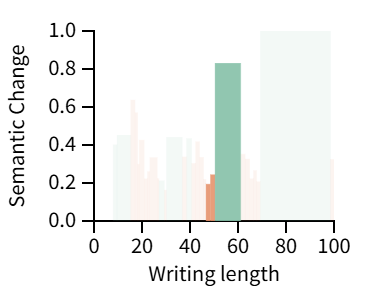} \\
\midrule
\textbf{T3} & An AI suggestion adds little new content, but the person follows it with a much more substantial contribution.
& Suggestion value, human compensation, semantic contribution
& \includegraphics[height=3cm,keepaspectratio]{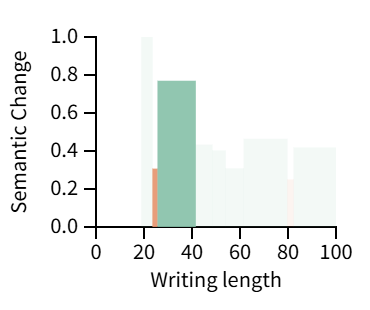} \\
\midrule
\textbf{T4} & The person and AI take short alternating turns and build the text together little by little.
& Turn taking, co-construction, interaction rhythm
& \includegraphics[height=3cm,keepaspectratio]{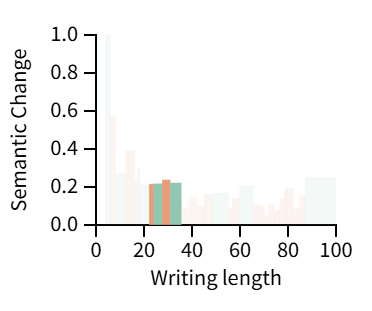} \\
\midrule
\textbf{T5} & During a back-and-forth exchange, the person consistently adds more new content than the AI.
& Contribution asymmetry, human agency, semantic contribution
& \includegraphics[height=3cm,keepaspectratio]{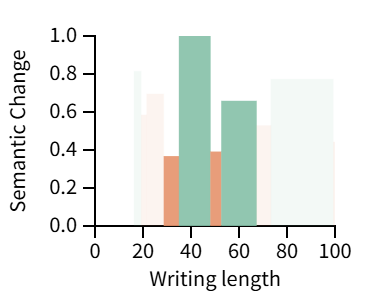} \\

\bottomrule
\end{tabular}
\caption{Representative user inputs (T1--T5) used in our evaluation. Each input consists of a natural language description and the corresponding feature visualization of the selected pattern.}
\Description{Five evaluation inputs, each pairing a natural-language pattern description with a small visualization of the selected co-writing event sequence.}
\end{table*}

\begin{table*}[t]
\centering
\small
\setlength{\tabcolsep}{6pt}
\renewcommand{\arraystretch}{1.2}
\begin{tabular}{@{}>{\centering\arraybackslash}m{0.05\textwidth}
                >{\raggedright\arraybackslash}m{0.37\textwidth}
                >{\raggedright\arraybackslash}m{0.20\textwidth}
                >{\centering\arraybackslash}m{0.28\textwidth}@{}}
\toprule
\textbf{ID} & \textbf{Verbatim Evaluation Input} & \textbf{Involved Domain Meanings} & \textbf{Selected Visual Pattern} \\
\midrule

\textbf{T6} & The AI introduces several new ideas, but the person responds with only a short passage that adds little.
& Idea uptake, limited elaboration, AI-led contribution
& \includegraphics[height=3cm,keepaspectratio]{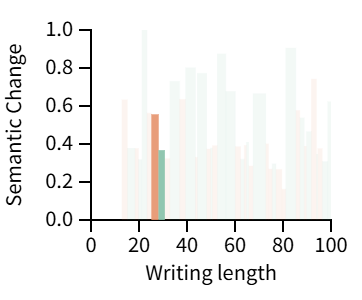} \\
\midrule
\textbf{T7} & The person and AI alternate turns, but most of the text comes from the person.
& Authorship balance, text contribution, supporting AI
& \includegraphics[height=3cm,keepaspectratio]{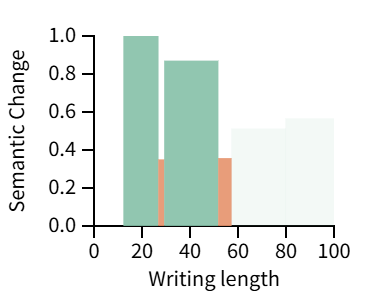} \\
\midrule
\textbf{T8} & The person keeps accepting AI suggestions even as each suggestion contributes less new content than the previous one.
& Reliance calibration, declining suggestion value, repeated acceptance
& \includegraphics[height=3cm,keepaspectratio]{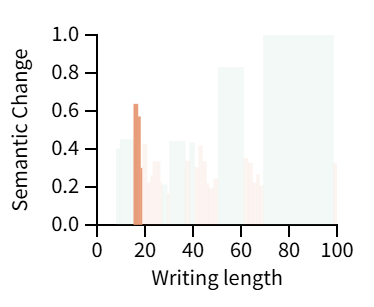} \\
\midrule
\textbf{T9} & Several accepted AI suggestions become less substantial, after which the person returns to independent writing and contributes more.
& Agency recovery, adaptive reliance, semantic contribution
& \includegraphics[height=3cm,keepaspectratio]{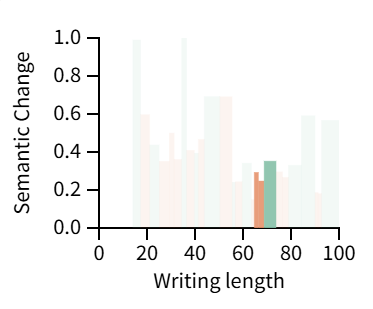} \\
\midrule
\textbf{T10} & The person’s own contributions become less substantial, so they turn to the AI, but the accepted suggestion also adds little.
& Help seeking, stalled progress, limited AI support
& \includegraphics[height=3cm,keepaspectratio]{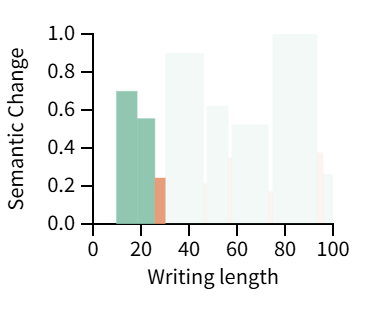} \\

\bottomrule
\end{tabular}
\caption{Representative user inputs (T6--T10) used in our evaluation. Each input consists of a natural language description and the corresponding feature visualization of the selected pattern.}
\Description{Five additional evaluation inputs, T6 through T10, pairing natural-language descriptions with visualized co-writing event sequences.}
\end{table*}

\begin{table*}[t]
\centering
\small
\setlength{\tabcolsep}{6pt}
\renewcommand{\arraystretch}{1.2}
\begin{tabular}{@{}>{\centering\arraybackslash}m{0.05\textwidth}
                >{\raggedright\arraybackslash}m{0.37\textwidth}
                >{\raggedright\arraybackslash}m{0.20\textwidth}
                >{\centering\arraybackslash}m{0.28\textwidth}@{}}
\toprule
\textbf{ID} & \textbf{Verbatim Evaluation Input} & \textbf{Involved Domain Meanings} & \textbf{Selected Visual Pattern} \\
\midrule

\textbf{T11} & The person writes, accepts an AI suggestion, and then writes again with a more substantial final contribution.
& AI stimulation, human elaboration, contribution sequence
& \includegraphics[height=3cm,keepaspectratio]{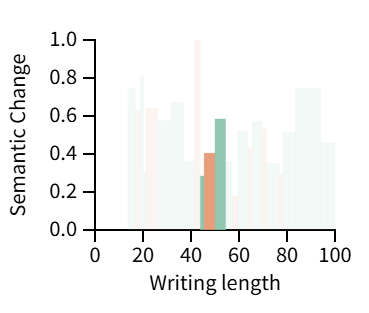} \\
\midrule
\textbf{T12} & The person clearly leads the exchange and uses the AI mainly to support their own direction.
& Human initiative, interaction control, AI support
& \includegraphics[height=3cm,keepaspectratio]{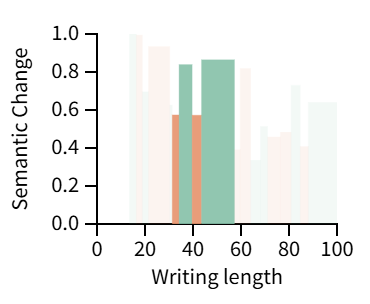} \\
\midrule
\textbf{T13} & After receiving several AI suggestions, the person starts contributing many new ideas on their own.
& AI scaffolding, independent contribution, regained momentum
& \includegraphics[height=3cm,keepaspectratio]{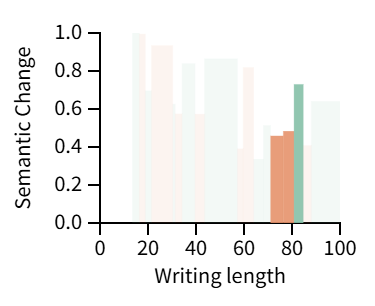} \\
\midrule
\textbf{T14} & The person writes most of the content first, and the AI adds only a small amount afterward.
& Human-led authorship, AI supplementation, contribution balance
& \includegraphics[height=3cm,keepaspectratio]{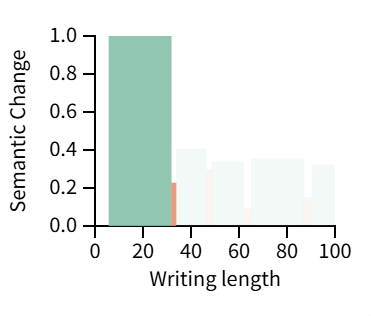} \\
\midrule
\textbf{T15} & The AI suggestions become more substantial, but the person’s contributions become less substantial after they resume writing.
& Contribution trends, AI influence, human agency
& \includegraphics[height=3cm,keepaspectratio]{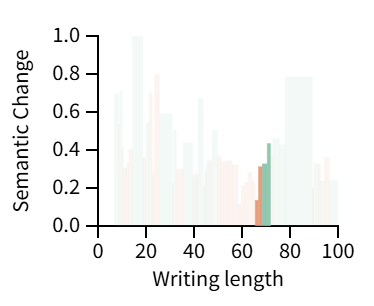} \\

\bottomrule
\end{tabular}
\caption{Representative user inputs (T11--T15) used in our evaluation. Each input consists of a natural language description and the corresponding feature visualization of the selected pattern.}
\Description{The final five evaluation inputs, T11 through T15, pairing natural-language descriptions with visualized co-writing event sequences.}
\end{table*}

\clearpage

\end{document}